\documentclass[12pt]{article}
\usepackage{amsmath,amssymb,bm,bbm,amsthm}
\usepackage{fullpage}

\usepackage{authblk}

\usepackage{enumitem}
\usepackage{algorithmicx, algorithm, setspace,algpseudocode}
\usepackage{graphicx} 
\usepackage{xcolor}
\usepackage{setspace}

\usepackage{subcaption}
\usepackage{booktabs}
\usepackage[normalem]{ulem} 

\usepackage{float}
\usepackage{mathtools, amssymb}
\usepackage[round]{natbib}
\usepackage[hidelinks]{hyperref}

\usepackage{mdframed}
\newmdenv[topline=false, bottomline=false, rightline=false,
          linewidth=1.5pt, linecolor=black!30,
          innerleftmargin=0.8em, innertopmargin=2pt, innerbottommargin=2pt,
          skipabove=4pt, skipbelow=4pt]{runex}

\renewcommand{\P}{\mathbb{P}} 
\newcommand{\Prob}{\P}
\newcommand{\E}{\mathbb{E}} 

\newcommand{\N}{\mathbb{N}} 

\DeclarePairedDelimiter\floor{\lfloor}{\rfloor} 
\renewcommand\mid{\mkern4mu{|}\mkern4mu} 

\newcommand{\Ftrue}[2]{\mathbb{F}\left(#1 \mid #2\right)}
\newcommand{\Hhat}[2]{\hat{\mathbb{H}}_n\left(#1 \mid #2\right)}
\newcommand{\Qtrue}[2]{\mathbb{Q}\left(#1 \mid #2\right)}
\newcommand{\Qhat}[2]{\hat{\mathbb{Q}}_n\left(#1 \mid #2\right)}

\makeatletter
\newcommand{\Fhat}{\@ifnextchar^{\Fhat@sup}{\Fhat@sup^{}}}
\def\Fhat@sup^#1#2#3{\hat{\mathbb{F}}^{#1}_n\left(#2 \mid #3\right)}
\makeatother

\newcommand{\hwix}[2]{\hat w_{n, #1}(#2)}

\newtheorem{lemma}{Lemma}[section]
\newtheorem{prop}{Proposition}[section]

\newtheorem{theorem}{Theorem}[section]
\newtheorem{asm}{Assumption}[section]
\newtheorem{remark}{Remark}[section]

\let\hat\widehat
\let\tilde\widetilde

\title{\textbf{Individualized predictive uncertainty via distributional random forests}}

\author[1]{Erin Craig\thanks{Corresponding author: \href{mailto:ercr@umich.edu}{ercr@umich.edu}}}
\author[2]{Jeffrey N\"af}
\author[3]{Snigdha Panigrahi}
\affil[1]{Department of Biostatistics, University of Michigan, Ann Arbor, MI, USA}
\affil[2]{Geneva School of Economics and Management, University of Geneva, Geneva, Switzerland}
\affil[3]{Department of Statistics, University of Michigan, Ann Arbor, MI, USA}
\date{}

\begin{document}

\maketitle
\vspace{-1em}


\begin{abstract}
Reliable prediction requires knowing not only what to predict but how much to trust each prediction. 
We propose distributional random forest prediction intervals (DRF-PI), a method that uses a single forest to construct and locally recalibrate prediction intervals for any base model, without parametric distributional assumptions or additional data splitting or model fitting.
DRF-PI trades the finite-sample marginal validity of conformal methods for asymptotic conditional validity at each test point, uniformly over miscoverage levels. 
Even when the base model is a black box, the forest weights identify regions of covariate space with similar error distributions and, at each test point, reveal which observations support the interval and provide estimates of the base model's local bias.
Thus, DRF-PI provides local diagnostics that link predictive uncertainty to underlying heterogeneity, offering insights not available from conformal methods or black-box predictors such as foundation models. 
Across simulations, real-world benchmarks, and a large pan-cancer study, DRF-PI adapts to unknown heterogeneity, covering more reliably across test points than conformal baselines while giving narrower intervals where the base model is accurate.
\end{abstract}

\section{Introduction}
\label{sec:intro}

A model can predict well on average yet make unreliable predictions for some individuals, depending on their covariate values.
In high-stakes applications such as medicine, where clinicians must make decisions for each patient rather than for the population, such unreliability at the individual level can lead to harmful decisions~\citep{banerji2023clinical,chakraborti2025personalized}.
Formally, consider i.i.d.\ observations $(\bm{x}_i, y_i)$ of covariates $\bm{X} \in \mathbb{R}^p$ and a continuous response $Y \in \mathbb{R}$, and a base model $\hat f$ for $\mathbb{E}[Y \mid \bm{X} = \bm{x}]$, fitted on a training subset; the remaining data are held out for calibration.
Our goal is to quantify the uncertainty in $\hat f(\bm{x})$ at each test point $\bm{x}$, and to explain it: to identify which calibration observations each estimate is based on, and where in the covariate space the model is unreliable.

\begin{figure}[H]
  \centering
  \includegraphics[width=\textwidth]{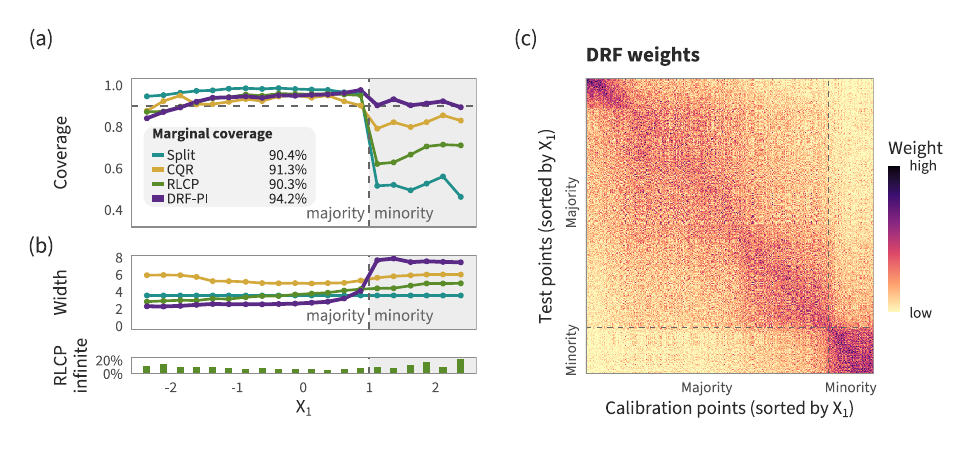}
  \vspace*{-1cm}
\caption{\textbf{Coverage (a), width (b), and DRF weights (c)} of $90\%$ prediction intervals in a simulation with a latent minority group ($X_1 > 1$, shaded).
  Split conformal, CQR, and RLCP (Gaussian kernel) undercover the minority despite nominal marginal coverage; DRF-PI comes close to nominal coverage in both groups, and is narrowest in the majority.
  Bars below (b): percentage of RLCP intervals that are infinite.
  In (c), test and calibration points are sorted by $X_1$; without the group labels, the DRF weights separate the minority from the majority.
  Details in Section~\ref{sec:method}.}
\label{fig:motivating}
\end{figure}

Consider a dataset with two latent groups, a large majority and a small minority, whose responses depend on different covariates (Figure~\ref{fig:motivating}).
A linear regression fit to the pooled data is misspecified for the minority.
Split conformal prediction~\citep{lei2018distribution}, conformalized quantile regression (CQR)~\citep{romano2019conformalized}, and randomly-localized conformal prediction (RLCP)~\citep{hore2025conformal} all undercover the minority (Figure~\ref{fig:motivating}a).
Our method, \textit{distributional random forest prediction intervals (DRF-PI)}, achieves near-nominal coverage in both groups, with the narrowest intervals where the base model is accurate (Figure~\ref{fig:motivating}b).

Such heterogeneity in the relationship between the response and covariates is common in real data but rarely known in advance.
Guarantees for each individual are \emph{the ultimate goal} of personalized uncertainty quantification~\citep{chakraborti2025personalized}, but without further assumptions on the data-generating distribution, nontrivial prediction sets with finite-sample coverage conditional on the test covariates are unattainable~\citep{vovk2012conditional,barber2021limits}.
Conformal prediction instead guarantees coverage on average over individuals.
Localized and conditional extensions of conformal prediction~\citep{guan2023localized,gibbs2025conformal,hore2025conformal} require a kernel or function class fixed before calibration, which is hard to choose when the source of heterogeneity is unknown.
Foundation models that return predicted distributions, such as TabPFN~\citep{hollmann2025accurate}, are black boxes with no coverage guarantees.

Our proposed method, DRF-PI, takes a different approach: it (i) estimates the distribution of the model's error at each test point using a distributional random forest (DRF)~\citep{DRF-paper} fit to a calibration dataset; (ii) recalibrates it locally; and (iii) uses the forest weights to show which observations in the calibration set influence each predicted interval.
It trades finite-sample marginal validity for asymptotic conditional validity at each test point.
Our contributions are:
\begin{itemize}[leftmargin=*]
  \item \textbf{Individualized prediction intervals around any base model} (Algorithm~\ref{alg:drf_interval}), without parametric assumptions, that adapt to heterogeneity not known in advance.
  \item \textbf{Local recalibration} (built into Algorithm~\ref{alg:drf_interval}) with consistency established in Theorem~\ref{thm: consistencycal}. This reuses the forest that constructs the initial prediction intervals, requiring no additional data splitting or model fitting. By contrast, a global conformal correction can leave local undercoverage unresolved or make it worse (Figure~\ref{fig:conformal_compare}).
  \item \textbf{Asymptotic conditional coverage} at each test point, uniformly over miscoverage levels, under assumptions standard in the random forest literature (Theorems~\ref{thm: asymptotic cov} and~\ref{thm: asymptotic cov unif}).
  \item \textbf{Similarity weights that reveal heterogeneity in the base model's accuracy}, even when the base model is a black box. They identify regions of covariate space with similarly distributed errors, and can be used to estimate the base model's local bias.
  \item \textbf{Empirical evaluation} on simulations, $19$ OpenML datasets, and a pan-cancer gene expression study ($p = 16{,}334$).
  Without access to subgroup labels, DRF-PI achieves more reliable coverage than conformal baselines, with narrower intervals where the base model is accurate. In the pan-cancer study, it performs comparably to Mondrian conformal prediction, which uses cancer type to calibrate separately within each group.
\end{itemize}

\section{Coverage guarantees and existing work}
\label{sec:related:work}

For a fixed $\alpha\in(0,1)$ and a test point with covariates $\bm{X}=\bm{x}$, the gold standard is to construct a $100(1-\alpha)\%$ prediction interval $\hat{C}_{1-\alpha}(\bm{x})$ for the response $Y$  that achieves pointwise conditional coverage:
\begin{equation}
\mathbb{P}\left(Y \in \widehat{C}_{1-\alpha}(\bm{X}) \mid \bm{X}=\bm{x}\right) \geq  1-\alpha.
\label{eqn: goldstandard}
\end{equation}
The probability in \eqref{eqn: goldstandard} is taken over the randomness in both the data used to construct the interval estimate $\hat{C}_{1-\alpha}(\bm{X})$ and the response $Y$ of the new observation, conditional on its covariates $\bm{X}=\bm{x}$.

Conformal prediction methods~\citep{lei2014distribution, romano2019conformalized, chernozhukov2021distributional} instead target finite-sample marginal coverage,
$$
\mathbb{P}\left(Y\in \widehat C_{1-\alpha}(\bm{X})\right)\geq 1-\alpha,
$$
which averages over the distribution of covariates $\bm{X}$ and does not ensure nominal coverage for an observation with a specific covariate value $\bm{X}=\bm{x}$.
As can be seen in Figure~\ref{fig:motivating}a, all methods achieve similar marginal coverage. 
However, this aggregate metric masks systematic undercoverage of the minority group and fails to reveal whether prediction intervals adequately capture variation in predictive uncertainty across the covariate space.

Recent extensions of conformal prediction seek to improve conditional coverage by adapting prediction intervals to heterogeneity across the covariate space.
They do so using adaptive conformity scores, predefined groups, or weights based on a user-chosen similarity measure.
Score-based methods build adaptivity into the conformity score, for example by normalizing residuals by an estimate of their conditional scale~\citep{lei2018distribution} or by conformalizing estimated conditional quantiles~\citep{romano2019conformalized}.
While these methods guarantee marginal coverage, their conditional coverage depends on how well the score captures heterogeneity in the conditional distribution.
A scale-normalized score, for instance, yields intervals symmetric around $\hat f(\bm{x})$ and therefore, cannot adjust for bias or skewness in the residuals.
Group-conditional methods, such as Mondrian conformal prediction~\citep{vovk2012conditional} and its extension to overlapping groups~\citep{gibbs2025conformal}, instead calibrate prediction intervals to achieve coverage within groups that must be specified in advance.
Localization methods~\citep{guan2023localized,hore2025conformal} weight calibration points by their similarity to each test point, requiring the user to specify a kernel and bandwidth.
Choosing these well requires knowing which covariates drive heterogeneity in the residual distribution, which is rarely known in advance; learning the similarity from the calibration data instead would require a further data split to preserve the finite-sample coverage guarantee.
Using all covariates in high dimensions suffers from the curse of dimensionality, and a single bandwidth may be inadequate for regions with different densities, such as a large majority and a small minority.
Moreover, strong localization with a small bandwidth can leave insufficient effective calibration data, resulting in infinitely wide prediction intervals, as for RLCP (bars below Figure~\ref{fig:motivating}b).

Pretrained tabular foundation models, such as TabPFN~\citep{hollmann2025accurate}, offer another possible route.
Although most commonly used for point prediction, many of these models output a full predictive distribution at each test point, from which prediction intervals can be obtained directly.
However, their intervals have no calibration or coverage guarantees, and the models are black boxes: their predictions are hard to interpret and, in our experience, can change substantially across software versions.

In this work, we take a different approach, using DRF to construct prediction intervals with asymptotic conditional coverage guarantees. 
While this property is shared by intervals based on consistent forest-based estimators of conditional quantiles \citep{meinshausen2006quantile,athey2019generalized,lu2021unified}, DRF is particularly well suited to this task: its splitting criterion targets heterogeneity in the entire conditional distribution rather than specific functionals, allowing conditional quantiles at arbitrary levels to be estimated from a single forest.
DRF has also been used within conformal prediction, to construct adaptive conformity scores that are then calibrated globally~\citep{qiu2026metric}; DRF-PI instead recalibrates locally at each test point.
We establish that the DRF-PI intervals, constructed around an arbitrary base model, achieve asymptotic conditional coverage at a given test point $\bm{x}$, uniformly over miscoverage levels.
These results, formalized in Theorems \ref{thm: asymptotic cov} and \ref{thm: asymptotic cov unif}, establish an asymptotic version of the gold-standard guarantee in \eqref{eqn: goldstandard}.

\section{Method and relevant background}
\label{sec:method}

Throughout the paper, we assume i.i.d.\ observations $(\bm{x}_i,y_i)$, $i=1,\dots,N$, split into a training set  $\mathcal{D}_{\mathrm{tr}}$ of size $m$ and a calibration set  $\mathcal{D}_{\mathrm{cal}}$ of size $n$, with $N=m+n$. 
We use the training set to fit a base model $\hat f$ and the calibration set to construct prediction intervals that quantify uncertainty in the predictions of the model $\hat f$, with nominal coverage $1-\alpha$ for a user-specified miscoverage level $\alpha \in (0,1)$.
We first review DRF and show how it yields predictions at a new test point $\bm{x}$, and then propose our method, DRF-PI, which uses a fitted DRF to obtain and locally recalibrate a prediction interval for $\bm{x}$.

\subsection{A brief review of DRF}
\label{sec:method:review}

A DRF~\citep{DRF-paper} is an ensemble of decision trees in which splits are chosen to detect changes in the full conditional distribution of the response $Y$. 
Similar to classification and regression trees~\citep{breiman2001random}, each DRF tree fitted to response observations $y_i$ is grown by recursively applying binary splits to the covariate space, partitioning the observations into left and right child nodes, $\mathcal{I}_L$ and $\mathcal{I}_R$.
Each split in a DRF tree is chosen to maximize the Maximum Mean Discrepancy (MMD) criterion~\citep{gretton2007kernel}, given by
\[
\widehat{\mathrm{MMD}}_k^2(\mathcal{I}_L, \mathcal{I}_R)=    \frac{1}{|\mathcal{I}_L|^2}\sum_{i,j\in \mathcal{I}_L} k(y_i,y_j)
    +\frac{1}{|\mathcal{I}_R|^2}\sum_{i,j\in \mathcal{I}_R} k(y_i,y_j)
    -\frac{2}{|\mathcal{I}_L|\,|\mathcal{I}_R|}\sum_{(i,j)\in \mathcal{I}_L\times \mathcal{I}_R} k(y_i,y_j),
  \]
where $k$ is a bounded characteristic kernel that is jointly continuous in its arguments. 
An example of such a kernel is the Gaussian kernel $k(y_i,y_j)=\exp\{-(y_i-y_j)^2/(2h^2)\}$ with bandwidth $h$.
We use this kernel throughout our theoretical analysis and experiments, with $h$ selected by the median heuristic, following \citet{DRF-paper}.

For any $\bm{x}$, a DRF assigns each observation $i$ a weight
\begin{equation}
  \hwix{i}{\bm{x}} =
  \underbrace{\frac{1}{n_{tree}} \sum_{b=1}^{n_{tree}}}_{\text{average over trees}}
  \frac{\overbrace{\mathbbm{1}\{i \in \widehat{\mathcal{L}}_b(\bm{x})\}}^{\text{$i$ shares $\bm{x}$'s leaf}}}
       {\underbrace{|\widehat{\mathcal{L}}_b(\bm{x})|}_{\text{leaf size}}},
  \label{eqn:drf-weights}
\end{equation}
where $\widehat{\mathcal{L}}_b(\bm{x})$ is the set of observations used by tree $b$ that fall in the terminal node containing $\bm{x}$.
The DRF weights are nonnegative and sum to one.
Each weight $\hwix{i}{\bm{x}}$ measures the similarity between observation $i$ and $\bm{x}$: observation $i$ receives a large weight if it shares a terminal node with $\bm{x}$ in many trees, with each tree's contribution normalized by the node's size.
Observations with large weights are therefore expected to have similar conditional distributions to that at $\bm{x}$, and the empirical distribution weighted by the DRF weights provides an estimate of the conditional distribution at $\bm{x}$.

\subsection{Constructing prediction intervals with DRF}
\label{sec:method:step1}

Given a test point $\bm{x}$ at which we wish to construct a prediction interval, and a base model $\hat f$ for the conditional mean $\mathbb{E}[Y \mid \bm{X} = \bm{x}]$, fitted on the training data $\mathcal{D}_{\mathrm{tr}}$, DRF-PI proceeds in two steps. 
First, estimate the conditional residual distribution, by fitting a DRF to out-of-sample residuals. Use this to form an initial prediction interval for $\bm{x}$.
Second, check local calibration near $\bm{x}$ and widen the interval if needed.
Algorithm~\ref{alg:drf_interval} gives the full procedure.

\begin{algorithm}[H]
\caption{DRF-PI: Locally recalibrated prediction intervals via DRF}
\label{alg:drf_interval}
  \textbf{Input:} Observations $(\bm{x}_i, y_i)$, $i = 1, \dots, N$, with $\bm{x}_i \in \mathbb{R}^p$ and $y_i \in \mathbb{R}$;\\
  \phantom{Input::    }Target coverage $1 - \alpha$ with $\alpha \in (0,1)$.\\
  \textbf{Output:} $\tilde{C}_{1-\alpha}(\cdot)$, a function that gives a prediction interval at any new point $\bm{x}$.
  \vspace{1ex}
  \hrule
  \vspace{1ex}
  \textbf{Step 1: Estimate the conditional residual distribution.}
  \begin{enumerate}
    \item \textbf{Divide the sample} into a training set $\mathcal{D}_{\mathrm{tr}}$ and a calibration set $\mathcal{D}_{\mathrm{cal}}$ of size $n$.
    \item \textbf{Fit a base model} $\hat{f}$ on $\mathcal{D}_{\mathrm{tr}}$, using any regression method, to estimate $\mathbb{E}[Y \mid \bm{X} = \bm{x}]$. For each $i \in \mathcal{D}_{\mathrm{cal}}$, form the out-of-sample residual $ r_i = y_i - \hat{f}(\bm{x}_i)$.
    \item \textbf{Fit a DRF} to $\{(\bm{x}_i, r_i)\}_{i \in \mathcal{D}_{\mathrm{cal}}}$, using honest splitting. Its weights $\hwix{i}{\bm{x}}$ define the estimated conditional residual distribution $\Fhat{\cdot}{\bm{x}; \mathcal{D}_{\mathrm{tr}}}$ and its quantiles $\Qhat{\tau}{\bm{x}; \mathcal{D}_{\mathrm{tr}}}$.
  \end{enumerate}
  \textbf{Step 2: Check calibration near $\bm{x}$ and widen the interval if needed.}
  \begin{enumerate}[resume]
    \item \textbf{Compute out-of-bag PIT values.} For each $i \in \mathcal{D}_{\mathrm{cal}}$, set
    \begin{equation*}
      u_{n,i} = \Fhat^{(-i)}{r_i}{\bm{x}_i; \mathcal{D}_{\mathrm{tr}}},
    \end{equation*}
    where $\Fhat^{(-i)}{\cdot}{\bm{x}_i; \mathcal{D}_{\mathrm{tr}}}$ is the out-of-bag DRF estimate at $\bm{x}_i$.
    \item \textbf{Form the calibration curve at $\bm{x}$:} $\Hhat{t}{\bm{x}; \mathcal{D}_{\mathrm{tr}}} = \sum_{i=1}^n \hwix{i}{\bm{x}}\,\mathbbm{1}\{u_{n,i} \le t\}.$
    \item \textbf{Move the quantile levels outward.} Set
    \begin{equation*}
      \begin{gathered}
        \tilde\tau_{\mathrm{lo}} = \min\big\{\alpha/2,\ \inf\{t : \Hhat{t}{\bm{x}; \mathcal{D}_{\mathrm{tr}}} \ge \alpha/2\}\big\},\\
        \tilde\tau_{\mathrm{hi}} = \max\big\{1-\alpha/2,\ \inf\{t : \Hhat{t}{\bm{x}; \mathcal{D}_{\mathrm{tr}}} \ge 1-\alpha/2\}\big\}.
      \end{gathered}
    \end{equation*}    
    \item \textbf{Report the interval:}
    \begin{equation*}
      \tilde C_{1-\alpha}(\bm{x}) = \big[\hat f(\bm{x}) + \Qhat{\tilde\tau_{\mathrm{lo}}}{\bm{x}; \mathcal{D}_{\mathrm{tr}}},\; \hat f(\bm{x}) + \Qhat{\tilde\tau_{\mathrm{hi}}}{\bm{x}; \mathcal{D}_{\mathrm{tr}}}\big].
    \end{equation*}
  \end{enumerate}
\end{algorithm}

\paragraph{Step 1: Estimate the conditional residual distribution.}
Conditional on $\mathcal{D}_{\mathrm{tr}}$, the base model $\hat f$ is fixed and the calibration residuals are i.i.d.
Our target is therefore the distribution of the residual $y - \hat f(\bm{x})$ given $\bm{x}$ and $\mathcal{D}_{\mathrm{tr}}$, which we estimate by fitting a DRF to the calibration data with residuals as responses and covariates as predictors.

The resulting DRF estimates the conditional residual distribution at $\bm{x}$ using the empirical distribution of the calibration residuals, weighted by its fitted weights $\hwix{i}{\bm{x}}$ of \eqref{eqn:drf-weights}:
\begin{equation}
  \Fhat{t}{\bm{x}; \mathcal{D}_{\mathrm{tr}}} = \sum_{i=1}^n \hwix{i}{\bm{x}}\,\mathbbm{1}\{r_i \le t\}.
  \label{eqn:drf-cdf}
\end{equation}
Its $\tau$-th quantile is
\begin{equation}
  \Qhat{\tau}{\bm{x}; \mathcal{D}_{\mathrm{tr}}} = \inf\left\{ t\in \mathbb{R}: \Fhat{t}{\bm{x}; \mathcal{D}_{\mathrm{tr}}}\geq \tau\right\}, \quad \tau \in (0,1),
  \label{eqn:drf:quantile}
\end{equation}
and shifting its $\alpha/2$ and $1-\alpha/2$ quantiles by $\hat f(\bm{x})$ gives the initial prediction interval
\begin{equation}
  \hat{C}_{1-\alpha}(\bm{x}) = \big[\hat{f}(\bm{x}) + \Qhat{\alpha/2}{\bm{x}; \mathcal{D}_{\mathrm{tr}}},\; \hat{f}(\bm{x}) + \Qhat{1-\alpha/2}{\bm{x}; \mathcal{D}_{\mathrm{tr}}}\big].
  \label{eqn:interval}
\end{equation}
Since both endpoints of the interval are quantiles of a single estimated distribution, they are ordered by construction.
This avoids quantile crossing, which can occur when the two quantiles are estimated by separate models, as in quantile regression.

By fitting the DRF to the residuals, we leverage the variation already explained by the base model, potentially simplifying the conditional distribution that the DRF must learn and allowing it to focus on the remaining distributional heterogeneity. 
Although the extent of this advantage depends on the quality of the base model and improvements are not always guaranteed, our numerical experiments show that fitting the DRF to the residuals frequently outperformed modeling the response directly and was never substantially inferior across the numerical examples considered (see examples in Appendix~\ref{app:y_vs_r}).

\paragraph{Step 2: Check calibration near $\bm{x}$ and widen the interval.}
The initial interval achieves asymptotic conditional coverage (Theorem~\ref{thm: asymptotic cov}(a) and Theorem~\ref{thm: asymptotic cov unif}(a)) but may undercover in finite samples, especially when the calibration set is small.
This second step corrects for this using the same DRF, without additional data splitting or model fitting: it adjusts only the quantile levels at which the interval endpoints are computed. 
This is possible because DRF estimates the entire conditional residual distribution at $\bm{x}$, allowing conditional quantiles to be evaluated at levels that need not be prespecified.

For each calibration point $i$, let $\Fhat^{(-i)}{\cdot}{\bm{x}_i; \mathcal{D}_{\mathrm{tr}}}$ denote the DRF estimate of the residual distribution at $\bm{x}_i$ from the trees that did not use observation $i$.
Its PIT value is
\begin{equation}
  u_{n,i} = \Fhat^{(-i)}{r_i}{\bm{x}_i; \mathcal{D}_{\mathrm{tr}}},
  \label{eqn:pit}
\end{equation}
the level at which its observed residual falls within its out-of-bag estimated distribution.
If the estimated distributions are well calibrated, the PIT values are uniformly distributed on $[0,1]$: for example, approximately $10\%$ of the residuals fall below the 10th percentile of their estimated distributions.

To assess calibration near a test point $\bm{x}$, we weight the PIT values by the DRF weights, which gives the local calibration curve at $\bm{x}$:
\begin{equation}
  \Hhat{t}{\bm{x}; \mathcal{D}_{\mathrm{tr}}} = \sum_{i=1}^n \hwix{i}{\bm{x}}\,\mathbbm{1}\{u_{n,i} \le t\}.
  \label{eqn: calcurve}
\end{equation}
This is the weighted proportion of calibration points near $\bm{x}$ whose residuals fall at or below level $t$ of their estimated distributions.
Theorem~\ref{thm: consistencycal} of Section~\ref{sec: theory} shows that, for a forest grown using honest splitting, $\Hhat{t}{\bm{x}; \mathcal{D}_{\mathrm{tr}}} \approx t$ when the DRF is well calibrated near $\bm{x}$; departures from $t$ indicate local miscalibration.\footnote{
Honest splitting, in which the observations that determine a tree's splits are disjoint from those that populate its leaves, ensures that the weight $\hwix{i}{\bm{x}}$ does not depend on the residual $r_i$; we therefore use it throughout.}
For example, $\Hhat{\alpha/2}{\bm{x}; \mathcal{D}_{\mathrm{tr}}} > \alpha/2$ means that more than $\alpha/2$ of the residuals near $\bm{x}$ fell below their estimated $\alpha/2$ quantile, so the lower endpoint of the initial interval is not low enough.
We adjust for shortfalls by moving the quantile levels outward, to the levels at which the calibration curve attains $\alpha/2$ and $1-\alpha/2$:
\begin{align}
    \begin{gathered}
      \tilde\tau_{\mathrm{lo}} = \min\left\{\alpha/2,\ \inf\left\{t : \Hhat{t}{\bm{x}; \mathcal{D}_{\mathrm{tr}}} \ge \alpha/2\right\}\right\},\\
      \tilde\tau_{\mathrm{hi}} = \max\left\{1-\alpha/2,\ \inf\left\{t : \Hhat{t}{\bm{x}; \mathcal{D}_{\mathrm{tr}}} \ge 1-\alpha/2\right\}\right\}.
    \end{gathered}
    \label{eqn: quantilelevels}
\end{align}
The final DRF-PI interval is
\begin{equation}
  \tilde C_{1-\alpha}(\bm{x}) = \big[\hat f(\bm{x}) + \Qhat{\tilde\tau_{\mathrm{lo}}}{\bm{x}; \mathcal{D}_{\mathrm{tr}}},\; \hat f(\bm{x}) + \Qhat{\tilde\tau_{\mathrm{hi}}}{\bm{x}; \mathcal{D}_{\mathrm{tr}}}\big].
  \label{eqn:interval-final}
\end{equation}

The minimum and maximum in \eqref{eqn: quantilelevels} ensure that the levels move only outward.
The calibration curve can also reveal overcoverage, and the same construction could be used to narrow the interval, but we only widen: $\tilde C_{1-\alpha}(\bm{x})$ then contains $\hat C_{1-\alpha}(\bm{x})$ and inherits its coverage guarantee (Theorem~\ref{thm: asymptotic cov}(b) and Theorem~\ref{thm: asymptotic cov unif}(b)).

\begin{figure}[H]
  \centering
  \includegraphics[width=\textwidth]{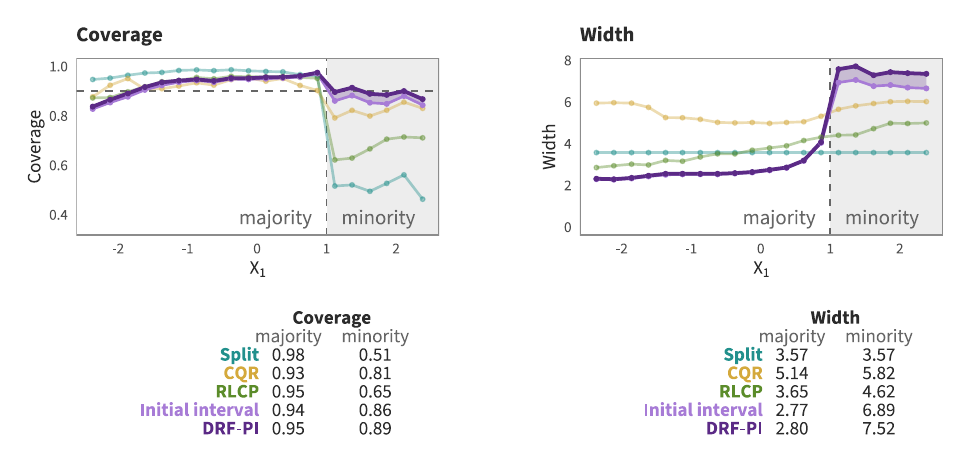}
  \caption{\textbf{DRF-PI compared with split conformal prediction, CQR, and RLCP in the two-group example} with $300$ calibration observations: local coverage (left) and mean interval width (right) of nominal $90\%$ prediction intervals on $10{,}000$ test points, binned by $x_1$ into bins of width $0.25$ as in Figure~\ref{fig:motivating}.
  The line labeled ``Initial interval'' is the interval from Step 1, and the shaded band shows the change made by Step 2.
  Split conformal, CQR, and RLCP are shown faded for reference.
  The numbers below each panel are means within each group.}
  \label{fig:widening}
\end{figure}

\paragraph{A data example illustrating Algorithm~\ref{alg:drf_interval}.}
We illustrate the method using i.i.d. simulated data with two latent subgroups.
The covariates are $\bm{x} \sim N(\bm{0}, I_p)$ with $p = 10$, and
\begin{equation}
  y = \begin{cases}
    \bm{x}^\top \bm{\beta}^{(1)} + \varepsilon & \text{if } x_1 \le 1 \quad \text{(majority group)},\\
    \bm{x}^\top \bm{\beta}^{(2)} + \varepsilon & \text{if } x_1 > 1 \quad \text{(minority group)},
  \end{cases}
  \qquad \varepsilon \sim N(0, 1/4),
\end{equation}
where $\bm{\beta}^{(1)} = (1,1,1,1,1,0,0,0,0,0)$ and $\bm{\beta}^{(2)} = (0,0,0,0,0,1,1,1,1,1)$, so that the response depends on disjoint sets of covariates in the two groups.
The majority group comprises about $84\%$ of observations and the minority group about $16\%$.
We draw $1{,}000$ training, $300$ calibration, and $10{,}000$ test observations, applying Algorithm~\ref{alg:drf_interval} with $\alpha=0.1$, a linear regression base model $\hat f$, and a DRF with $2{,}000$ trees and minimum node size $5$.
Figures~\ref{fig:motivating} and~\ref{fig:widening} report mean exact conditional coverage (computed under the known data-generating process) and mean interval width across test points in $x_1$-bins of width $0.25$.


\textit{Step 1.}
The base model fits the majority group well but the minority group poorly, so the calibration residuals are small for $x_1 \le 1$ and larger for $x_1 > 1$.
Without knowledge of the true group labels, DRF captures this heterogeneity by assigning higher weights to observations within the same group, as shown in Figure~\ref{fig:motivating}c.
The widths of the initial intervals adapt accordingly (mean width $2.77$ in the majority and $6.89$ in the minority), but with only $300$ calibration observations their coverage falls short in the minority group, at $0.86$.

\textit{Step 2.}
The calibration check detects this undercoverage and moves the quantile levels outward where it occurs.
The shaded bands in Figure~\ref{fig:widening} show the effect.

\textit{Comparison with conformal methods.}
Figure~\ref{fig:widening} compares DRF-PI with split conformal prediction, RLCP, and CQR on the same data.
Split conformal prediction uses a single width for all test points and has coverage $0.51$ in the minority group.
CQR adapts its width slightly but reaches only $0.81$ in the minority, and RLCP only $0.65$, with $8.8\%$ of its intervals infinite: its Gaussian kernel weights all ten covariates equally, although only one of them separates the groups.
DRF-PI is close to the desired coverage in both groups, with widths about half those of CQR for the majority (2.80 vs.\ 5.14) and appropriately larger for the minority (7.52 vs.\ 5.82).

\subsection{Why not conformalize the DRF-predicted residuals?}
\label{sec:method:conformalize}

A natural alternative to DRF-PI is to conformalize the initial DRF interval using a global correction, as in CQR~\citep{romano2019conformalized}, to guarantee finite-sample marginal coverage. 
How does this strategy compare with local recalibration at each test point?

Concretely, one would split the calibration set into two halves, $\mathcal{D}_{\mathrm{cal},1}$ and $\mathcal{D}_{\mathrm{cal},2}$, fit DRF on $\mathcal{D}_{\mathrm{cal},1}$ to compute the two conditional quantile estimates, and obtain the CQR correction $\hat q$ as the $\lceil (1-\alpha)(n_2+1) \rceil$-th smallest conformity score
evaluated on $\mathcal{D}_{\mathrm{cal},2}$, where $n_2 = |\mathcal{D}_{\mathrm{cal},2}|$.
The result has the finite-sample marginal coverage guarantee.
However, the correction $\hat q$ is based on the \emph{pooled} distribution of conformity scores over all calibration points.
Such a global correction can fail to adequately address local miscalibration, potentially yielding unnecessarily wide intervals in some regions while, as we show next, leaving substantial undercoverage in others.

Consider a population with two latent groups as in our running example (majority and minority), and let $c_{\mathrm{maj}}$ and $c_{\mathrm{min}}$ denote the coverage of the initial interval in each. 
Marginal coverage is a weighted average of the two, and the sign of $\hat q$ depends on how this average compares with $1-\alpha$.
There are three possible settings.
\begin{enumerate}[leftmargin=*]
    \item \textbf{The initial interval is marginally calibrated.} 
    Then $\hat q \approx 0$ and the intervals are essentially unchanged, even though they may be miscalibrated within groups: the majority can overcover and the minority undercover while the two average to $1-\alpha$. 

    \item \textbf{The initial interval marginally overcovers.} 
    Because the majority dominates the marginal average, this can happen even when the minority undercovers.
    Then $\hat q < 0$ and every interval is shrunk, including the test points in the minority group, which may already be below $1-\alpha$. Conformalizing can therefore lower minority coverage further.

    \item \textbf{The initial interval marginally undercovers.}  
    Then $\hat q > 0$ and every interval is widened. 
    The majority, whose intervals may already have been wide enough, is widened too, and nothing guarantees that the minority's intervals become wide enough.
\end{enumerate}

\begin{figure}[t]
  \centering
  \includegraphics[width=\textwidth]{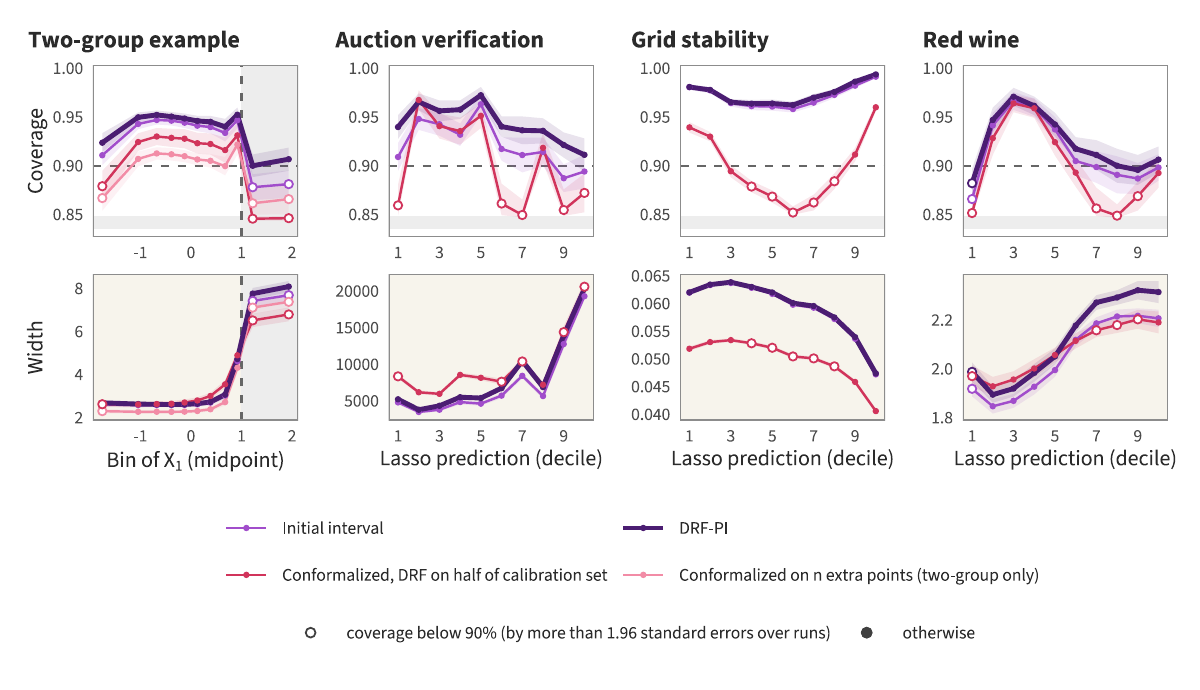}
    \caption{\textbf{Conformalizing the initial interval can lower coverage in the worst-covered groups; DRF-PI is more reliable.}
    Local coverage (top) and mean interval width (bottom) of nominal $90\%$ prediction intervals with a lasso base model, for the initial interval; the initial interval conformalized with a CQR-style global correction (DRF fit on half of the calibration set, correction computed on the other half); and DRF-PI.
    In the two-group panel only, a further line conformalizes the initial interval using $n$ extra points, with the DRF fit on the full calibration set: it still undercovers the minority group.
    Left: the Two-Group design of Section~\ref{sec:simulations}, binned by $x_1$.
    Other panels: OpenML datasets (Section~\ref{sec:openml}), binned by decile of the lasso prediction.
    Curves show averages over 50 simulation runs or random splits, with bands of $\pm 1.96$ standard errors. 
    Below $0.85$, the coverage axis is compressed (grey band).
    Open circles mark bins where coverage is below $90\%$ by more than $1.96$ standard errors.}
  \label{fig:conformal_compare}
\end{figure}

Our simulated and real-data examples illustrate the second scenario (Figure~\ref{fig:conformal_compare}).
We find that conformalization can create or exacerbate local undercoverage.
Conformalizing also requires splitting the calibration set, so that the DRF is fit with less data.
This, however, does not completely explain the shortfall.
In the two-group example, we perform an ablation study where we conformalize using an \textit{additional} sample of the same size as the calibration set, and the DRF is fit on the full calibration set. 
In this case, the conformalized intervals still undercover the minority group.
The same holds when conformalizing on the probability scale, as in distributional conformal prediction \citep{chernozhukov2021distributional}; see Appendix~\ref{app:dcp}.

\subsection{Interpretability and local diagnostics through the DRF weights}
\label{sec:method:more:uses}

Beyond their role in constructing and calibrating prediction intervals, the DRF weights serve as local diagnostic tools for understanding when and why predictions are unreliable and how they might be improved.
By contrast, standard conformal prediction methods and black-box approaches based on foundation models do not provide such diagnostic tools.

\paragraph{Diagnosing and improving local prediction bias.} The DRF weights can be used to estimate the mean of the residual at $\bm{x}$: $\hat m(\bm{x}) = \sum_j \hwix{j}{\bm{x}}\, r_j$. 
For a well-specified base model, $\hat m(\bm{x}) \approx 0$. 
Otherwise, $\hat m(\bm{x})$ estimates the bias of $\hat f$ at $\bm{x}$.
We may therefore improve the mean prediction from the base model using the DRF's prediction: use $\hat f(\bm{x}) + \hat m(\bm{x})$ in place of $\hat f(\bm{x})$.
This is one step of boosting, and it requires no additional model fitting.
This correction changes the point prediction but not the prediction \textit{interval}, which already accounts for the bias of $\hat f$ through the quantiles of the estimated residual distribution conditional on $\bm{x}$.

\begin{runex}
\textit{Example:} In our running two-group example, one round of boosting from the DRF reduced the test mean squared error from $0.61$ to $0.46$ in the majority group and from $7.13$ to $6.24$ in the minority group.
\end{runex}

\paragraph{Identifying difficult regions.} 
The DRF intervals adapt to regions where the base model $\hat f$ performs poorly, but practitioners may also want to locate these regions and describe them in terms of the covariates, to improve the model there or collect more data.
The out-of-bag DRF weights on the calibration set offer a way to identify these regions, for example through spectral clustering.
These weights reflect the forest's notion of similarity between observations ($\hwix{j}{\bm{x}_i}$ is the relevance of $\bm{x}_j$ for predicting the residual at $\bm{x}_i$), making them a natural similarity measure for clustering.\footnote{Out-of-bag weights are not symmetric in general; we define the similarity of observations $i$ and $j$ to be the average of $\hwix{j}{\bm{x}_i}$ and $\hwix{i}{\bm{x}_j}$.}
The resulting clusters group observations that are similar in feature space \textit{and} in their estimated residual distribution. Summarizing coverage, interval width, and bias by cluster shows where the base model's performance is poor.
Variable importance measures can further indicate which covariates describe heterogeneity in the residual distribution: globally, using the importance measure of \citet{DRF-paper}, or locally, by counting how often each covariate is used for splitting along the paths of a test point, or a cluster, through the trees.

The weights also give a pointwise measure of how much calibration data supports a prediction interval, the effective sample size:
\[
  \mathrm{ESS}(\bm{x}) = \frac{1}{\sum_j \hwix{j}{\bm{x}}^2}.
\]
A small ESS means that few calibration residuals determine the estimate at $\bm{x}$, so the tails in particular are noisy.
Unlike the cluster summaries, ESS does not require clustering: it can be computed at any $\bm{x}$ or averaged within clusters.
It is also useful for diagnosing wide prediction intervals: a wide interval with relatively high ESS reflects variability in the calibration residuals, whereas one with relatively low ESS reflects sparse calibration data.

\begin{figure}[t]
  \centering
  \includegraphics[width=\linewidth]{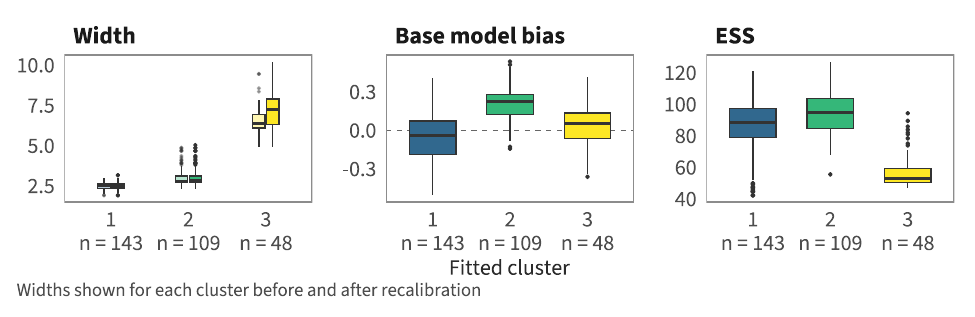}
  \caption{\textbf{Summaries of the fitted clusters in the two-group example:} interval width (before and after recalibration), estimated bias of the base model, and effective sample size, for the calibration observations in each cluster.
  The clusters are fitted by spectral clustering of the out-of-bag DRF weights on the calibration set. Cluster 3 corresponds to the minority group.}
  \label{fig:clusters}
\end{figure}

\begin{runex}
\textit{Example:} Spectral clustering of the calibration points ($k = 3$, chosen using the eigenvalues of the weight matrix) agreed with the true groups for all but one of the $300$ observations, splitting the majority group into two clusters.
A classification tree fit to the cluster labels separated the minority cluster with the rule $x_1 \ge 0.99$, close to the true boundary at $x_1 = 1$, and split the majority group at $x_1 \approx -0.18$.
We report example diagnostics on these clusters -- interval width, estimated base model bias, and effective sample size -- in Figure \ref{fig:clusters}.
Intervals were wider in the minority cluster; the median ESS was smaller in the minority cluster.
\end{runex}

\section{Theory}
\label{sec: theory}

In this section, we establish the theoretical guarantees for our proposed method. 
Specifically, (i) Theorems \ref{thm: asymptotic cov} and \ref{thm: asymptotic cov unif} establish coverage guarantees for the prediction intervals constructed by Algorithm \ref{alg:drf_interval}, and (ii) Theorem \ref{thm: consistencycal} provides a theoretical justification for the calibration check in Step 2 of Algorithm \ref{alg:drf_interval}, which compares the local calibration curve with the uniform reference distribution.

As stated earlier, we assume throughout that the training, calibration, and test observations are i.i.d, and following \cite{wager2018estimation, DRF-paper}, we work with the infinite-forest limit ($n_{tree}\to\infty$), eliminating additional randomness from a finite number of trees. 
These assumptions are not repeated in the statements of subsequent results.
Finally, all asymptotic results are derived with $|\mathcal{D}_{\mathrm{tr}}| = m$ held fixed and $|\mathcal{D}_{\mathrm{cal}}| = n \to \infty$.

\subsection{Assumptions and preliminaries}

We state the standard assumptions on the data (Assumptions \ref{dataass1}--\ref{dataass2}) and forest construction (Assumptions \ref{forestass1}--\ref{forestass5}) under which the theoretical guarantees for DRF hold. 
Under these assumptions, Lemma \ref{lem: Cevid}, due to \cite{DRF-paper}, establishes the consistency of the conditional residual distribution estimated by the random forest.

\begin{enumerate}[label=(\textbf{D\arabic*})]

\item\label{dataass1} (\textit{Bounded covariate support and density}) The covariate vector $\mathbf{X}$ takes values in $\mathcal X=[0,1]^p$ and its marginal distribution $P_{\mathbf{X}}$ admits a density bounded away from zero and infinity on $\mathcal X$.

\item\label{dataass2} (\textit{Lipschitz continuity of conditional residual distribution}) There exists a constant $L<\infty$ such that, for all $\bm x,\bm x'\in\mathcal X$, 
    \[
     \mathrm{MMD}_k(\mathbb{F}(\cdot \mid {\bm x};\mathcal{D}_{\mathrm{tr}}),\mathbb{F}(\cdot \mid {\bm x'};\mathcal{D}_{\mathrm{tr}}))\leq L\|\bm x-\bm x'\|.
     \]
     where $\mathbb{F}(\cdot \mid {\bm x};\mathcal{D}_{\mathrm{tr}} )$ denotes the conditional residual distribution given $\bm X=\bm x$ and $\mathrm{MMD}_k^2$ denotes the population squared Maximum Mean Discrepancy (MMD) associated with the kernel $k$, defined for any two distributions $P_1$ and $P_2$ with cdfs $\mathbb{P}_1$, $\mathbb{P}_2$ as
      \[
        \mathrm{MMD}_k^2(\mathbb{P}_1(\cdot),\mathbb{P}_2(\cdot))=\mathbb E[k(R,R')]+\mathbb E[k(Z,Z')]-2\mathbb E[k(R,Z)],
     \]
      with $R,R'\overset{\mathrm{i.i.d.}}{\sim} \mathbb{P}_1$ and $Z,Z'\overset{\mathrm{i.i.d.}}{\sim} \mathbb{P}_2$, and with all draws mutually independent. 
\end{enumerate}

\begin{enumerate}[label=(\textbf{F\arabic*})]
    \item\label{forestass1} (\textit{Honesty}) The data used for constructing each tree is split into two halves; the first is used for determining the splits and the second for populating the leaves and thus for estimating the response.  To ensure that the subsequent assumptions hold, the covariates from the second half may also be used to determine the splits, but their responses may not.
    \item\label{forestass2} (\textit{Random-split}) At every split point and for all feature dimensions $j=1,\ldots,p$, the probability that the split occurs along the feature $X_j$ is bounded from below by $\pi/p$ for some $\pi > 0$.
    \item\label{forestass3} (\textit{Symmetry}) The (randomized) output of a tree does not depend on the ordering of the training samples.
    \item\label{forestass4} (\textit{$\zeta$-regularity}) 
   After splitting a parent node, each child node contains at least a fraction $\zeta\leq 0.2$ of the parent's training samples. Moreover, the trees are grown until every leaf contains between $\kappa$ and $2\kappa - 1$ many observations for some fixed tuning parameter $\kappa \in \N$. 
    \item\label{forestass5}(\textit{Data sampling}) 
    To grow a tree, a subsample of size $s_n$ out of the $n$ training data points is sampled. 
    We consider $s_n=n^{\beta}$ with 
    $1 > \beta >  \left( 1 +  \frac{\log( (1-\zeta)^{-1})}{\log(\zeta^{-1})} \frac{\pi}{p} \right)^{-1}$,
   where $\zeta$ is chosen in~\ref{forestass4}.
\end{enumerate}

\begin{remark}
Intuitively, the bounded support and density condition in \ref{dataass1}  ensures that the covariates lie in a bounded region, with the covariate density neither vanishing nor becoming unbounded throughout this region.
Moreover, the restriction to the unit hypercube is without loss of generality whenever the covariate support is a bounded hyperrectangle, as coordinate-wise affine rescaling preserves both the density bounds and the partition structure of each tree in the forest.
The Lipschitz condition in \ref{dataass2}  ensures that nearby covariate values have similar conditional residual distributions, thereby justifying the use of neighboring observations to estimate the conditional residual distribution at a given covariate value.
The remaining assumptions (\ref{forestass1}--\ref{forestass5}) are standard in random forest theory; see, for example \cite{wager2018estimation, athey2019generalized, DRF-paper}.
\end{remark}

\begin{lemma}[Based on \cite{DRF-paper}]
    Suppose the data and forest construction satisfy Assumptions \ref{dataass1}--\ref{dataass2} and \ref{forestass1}--\ref{forestass5}, respectively.
    Then, at every continuity point $r$ of $\Ftrue{\cdot}{\bm{x};\mathcal{D}_{\mathrm{tr}}}$, and for any $\varepsilon > 0$,  as $n\to \infty$
    \[
     \Prob(|\Fhat{r}{\bm{x}, \mathcal{D}_{\mathrm{tr}}}-\Ftrue{r}{\bm{x}, \mathcal{D}_{\mathrm{tr}}}| > \varepsilon \mid \bm{X}= \bm{x}, D_{\mathrm{tr}} = \mathcal{D}_{\mathrm{tr}}) \to 0.
    \]
\label{lem: Cevid}
\end{lemma}

\vspace*{-1cm}
A proof of Lemma \ref{lem: Cevid}, adapted to our problem without reproducing the arguments of \cite{DRF-paper}, is provided in Appendix \ref{app:Cevid}.

\subsection{Coverage guarantees for DRF-PI}

Establishing coverage guarantees for the proposed prediction intervals requires both the consistency of the estimated conditional residual quantile in \eqref{eqn:drf:quantile} and the relationship between its population counterpart and the quantile of the conditional distribution of $Y$ given $\bm{X}=\bm{x}$. 
Before presenting these guarantees, we state Lemma \ref{lem:residual-quantile}, which establishes this relationship.

\begin{lemma}[Residual quantiles]
\label{lem:residual-quantile}
Let $\mathbb{F}(\cdot \mid {\bm x};\mathcal{D}_{\mathrm{tr}} )$ denote the cumulative distribution function (CDF) of the conditional residual distribution given $\bm X=\bm x$ and the training data $D_{\mathrm{tr}} = \mathcal{D}_{\mathrm{tr}}$, 
and define its quantile function
\[
\Qtrue{\tau}{\bm{x};\mathcal{D}_{\mathrm{tr}}}
= \inf\big\{r \in \mathbb{R} : \mathbb{F}(r\mid\bm{x};\mathcal{D}_{\mathrm{tr}}) \ge \tau\big\},
\qquad \tau \in (0,1).
\]
Let  $F_Y(\cdot\mid\bm{x})$ denote the conditional CDF of $Y$ given $\bm{X} = \bm{x}$ and let $Q_Y(\tau\mid\bm{x})$ denote its $\tau$-quantile.
Then, for every $\mathcal{D}_{\mathrm{tr}}$, it holds that
\begin{enumerate}
  \item[(a)] $\mathbb{F}(r\mid\bm{x};\mathcal{D}_{\mathrm{tr}}) = F_Y\big(r + \hat f(\bm{x})\mid\bm{x}\big)$, for all $r \in \mathbb{R}$, 
  
  \item[(b)] $ \Qtrue{\tau}{\bm{x};\mathcal{D}_{\mathrm{tr}}} = Q_Y(\tau\mid\bm{x}) - \hat f(\bm{x})$, for all $\tau\in (0,1)$.
\end{enumerate}
\end{lemma}

Proof of Lemma \ref{lem:residual-quantile} is included in Appendix \ref{app:res-quantile}.

\begin{remark}
Lemma \ref{lem:residual-quantile} establishes that, at the population level, constructing prediction intervals from the conditional distribution of the residuals and shifting them by the fitted value is equivalent to constructing prediction intervals directly from the conditional distribution of the response $Y$. 
We emphasize, however, that estimates of the two distributions may yield different interval estimates in practice, as discussed and numerically illustrated in Section \ref{sec:method}.
\end{remark}

Using consistency of the conditional residual distribution (Lemma~\ref{lem: Cevid}), Proposition \ref{prop:Quantileconsistency} proves consistency of the quantile estimates at continuity points of the quantile function.
Under the additional assumption that the response has a strictly increasing conditional CDF, we prove that consistency holds uniformly across quantile levels. 
These results provide the basis for the asymptotic coverage guarantees of DRF-PI in Theorem \ref{thm: asymptotic cov} and \ref{thm: asymptotic cov unif}.

\begin{prop}[(Uniform) Consistency of DRF quantiles]\label{prop:Quantileconsistency}
   Suppose the data satisfy Assumptions~\ref{dataass1}--\ref{dataass2} and the forest satisfies Assumptions~\ref{forestass1}--\ref{forestass5}. 
   \begin{enumerate}
    \item[(a)] It holds that, for every $\varepsilon>0$, as $n\to \infty$
       \begin{equation*}
        \Prob(|\Qhat{\tau}{\bm{x};\mathcal{D}_{\mathrm{tr}}}-\Qtrue{\tau}{\bm{x};\mathcal{D}_{\mathrm{tr}}}| > \varepsilon \mid \bm{X}= \bm{x}, D_{\mathrm{tr}} = \mathcal{D}_{\mathrm{tr}}) \to 0,
    \end{equation*}
    at every continuity point $\tau \in (0,1)$ of $\Qtrue{\tau}{\bm{x};\mathcal{D}_{\mathrm{tr}}}$.
    \item[(b)] If, in addition, the conditional CDF $F_Y(\cdot\mid\bm{x})$
        is strictly increasing, then, for every
        $\delta\in(0,1/2)$ and $\varepsilon>0$,
        as $n\to\infty$,
            \begin{equation*}
             \Prob(\sup_{\tau\in[\delta,1-\delta]} \big|\Qhat{\tau}{\bm{x};\mathcal{D}_{\mathrm{tr}}} - \Qtrue{\tau}{\bm{x};\mathcal{D}_{\mathrm{tr}}}\big| > \varepsilon \mid \bm{X}= \bm{x}, D_{\mathrm{tr}} = \mathcal{D}_{\mathrm{tr}}) \to 0.
           \end{equation*}
\end{enumerate}
\end{prop}

\vspace*{-0.5cm}
Proof of Proposition \ref{prop:Quantileconsistency} is included in Appendix \ref{app:consistency:quantile}. 

\medskip

Theorems~\ref{thm: asymptotic cov} and~\ref{thm: asymptotic cov unif} establish asymptotic conditional coverage guarantees of DRF-PI, at a fixed miscoverage level $\alpha$ and uniformly over miscoverage levels, respectively.
In particular, if the conditional CDF of the response is continuous and strictly increasing, the initial prediction intervals constructed by Step 1 of Algorithm~\ref{alg:drf_interval} achieve asymptotically exact conditional coverage, while the recalibrated intervals returned by Step 2 of Algorithm~\ref{alg:drf_interval} achieve asymptotic conditional coverage of at least $1-\alpha$.

\begin{theorem}[Level-specific asymptotic conditional coverage of DRF-PI]
\label{thm: asymptotic cov}
Suppose that the assumptions of Proposition~\ref{prop:Quantileconsistency}
hold and that $F_Y(\cdot\mid\bm{x})$ is continuous and strictly
increasing.
Then, for every fixed $\alpha\in(0,1)$, the following
coverage properties hold.
\begin{enumerate}
    \item[(a)] For the initial prediction interval
    $\hat C_{1-\alpha}(\bm{x})$ returned by
    Step 1 of Algorithm~\ref{alg:drf_interval}, as specified in \eqref{eqn:interval},
    \[
        \lim_{n\to\infty}
        \mathbb P\big(
            Y\in\hat C_{1-\alpha}(\bm{x})
            \mid \bm X=\bm{x}
        \big)=1-\alpha.
    \]

    \item[(b)] For the recalibrated prediction interval
    $\tilde C_{1-\alpha}(\bm{x})$ returned by
    Step 2 of Algorithm~\ref{alg:drf_interval}, as specified in \eqref{eqn:interval-final},
    \[
        \liminf_{n\to\infty}
        \mathbb P\big(
            Y\in\tilde C_{1-\alpha}(\bm{x})
            \mid \bm X=\bm{x}
        \big)\geq 1-\alpha.
    \]
\end{enumerate}
\end{theorem}

\begin{theorem}[Level-uniform asymptotic conditional coverage of DRF-PI]
\label{thm: asymptotic cov unif}
Under the assumptions of Theorem~\ref{thm: asymptotic cov}, the following coverage properties hold for every fixed
$\alpha_0\in(0,1)$.
\begin{enumerate}
    \item[(a)] For the initial prediction interval
    $\hat C_{1-\alpha}(\bm{x})$ returned by
    Step 1 of Algorithm~\ref{alg:drf_interval}, as specified in \eqref{eqn:interval},
    \[
        \lim_{n\to\infty}
        \sup_{\alpha\in[\alpha_0,1)}
        \left|
            \mathbb P\big(
                Y\in\hat C_{1-\alpha}(\bm{x})
                \mid \bm X=\bm{x}
            \big)-(1-\alpha)
        \right|=0.
    \]

    \item[(b)] For the recalibrated prediction interval
    $\tilde C_{1-\alpha}(\bm{x})$ returned by
    Step 2 of Algorithm~\ref{alg:drf_interval}, as specified in \eqref{eqn:interval-final},
    \[
        \liminf_{n\to\infty}
        \inf_{\alpha\in[\alpha_0,1)}
        \left\{
            \mathbb P\big(
                Y\in\tilde C_{1-\alpha}(\bm{x})
                \mid \bm X=\bm{x}
            \big)-(1-\alpha)
        \right\}\geq 0.
    \]
\end{enumerate}
\end{theorem}

Theorems~\ref{thm: asymptotic cov} and~\ref{thm: asymptotic cov unif} are proved in Appendix \ref{app:thm:cov} and Appendix \ref{app:thm:cov:unif}, respectively.

\subsection{Consistency of calibration curve}

Theorem~\ref{thm: consistencycal} establishes that, when the OOB-PIT values are consistent for their population counterparts on average with respect to the DRF weights at $\bm{x}$, the calibration curve converges in probability, uniformly in $t$, to the CDF of the uniform distribution on $[0,1]$, conditional on the training data and $\bm{X}=\bm{x}$.
This result provides a theoretical justification for using the uniform CDF as a reference when assessing local calibration of DRF-PI intervals, as implemented in Step 2 of Algorithm~\ref{alg:drf_interval}.

For $i \in \mathcal{D}_{\mathrm{cal}}$, recall the OOB-PIT value $u_{n,i}= \Fhat^{(-i)}{R_i}{\bm{X}_i;\mathcal{D}_{\mathrm{tr}}}$, and define its population counterpart $u_i^{\circ}= \Ftrue{R_i}{\bm{X}_i;\mathcal{D}_{\mathrm{tr}}}$.
We impose the following asymptotic condition on the OOB-PIT values $u_{n,i}$.

\begin{asm}[Weighted consistency of OOB-PIT values]
\label{ass:weighted_oob_pit}
Let
\[
\hat A_n(\bm{x}) = \sum_{i\in\mathcal{D}_{\mathrm{cal}}} \hat w_{n,i}(\bm{x})\,\big|u_{n,i}-u_i^{\circ}\big|.
\]
For every $\varepsilon>0$, we assume that, as $n\to\infty$,
$
\Prob\big(\hat A_n(\bm{x})>\varepsilon \,\big|\, \bm{X}=\bm{x},\, D_{\mathrm{tr}} = \mathcal{D}_{\mathrm{tr}}\big) \to 0.
$
\end{asm}

\begin{remark}
Assumption~\ref{ass:weighted_oob_pit} requires the OOB-PIT estimation errors to vanish on average under the local DRF weights, thereby focusing on calibration points relevant to $\bm{x}$. 
It imposes no restrictions on the dependence between the OOB-PIT values and weights, which are obtained from the same forest.
A sufficient condition for the assumption is that the errors vanish uniformly, i.e., $\max_{i\in\mathcal{D}_{\mathrm{cal}}}|u_{n,i}-u_i^{\circ}|\to0$ in probability, conditional on $\bm{X}=\bm{x}$ and $D_{\mathrm{tr}}=\mathcal{D}_{\mathrm{tr}}$, since the weights are nonnegative and sum to one.
\end{remark}

\begin{theorem}[Uniform consistency of calibration curve]
\label{thm: consistencycal}
Suppose Assumptions~\ref{forestass1}--\ref{forestass5} and Assumption~\ref{ass:weighted_oob_pit} hold, and $F_Y(\cdot\mid\bm{x}')$ is continuous for $P_{\bm{X}}$-almost every $\bm{x}'\in\mathcal{X}$.
Then, for every $\varepsilon>0$, the calibration curve
$
\Hhat{t}{\bm{x};\mathcal{D}_{\mathrm{tr}}} = \sum_{i\in\mathcal{D}_{\mathrm{cal}}} \hat w_{n,i}(\bm{x})\,\mathbf{1}\{u_{n,i}\le t\}
$ 
satisfies, as $n\to\infty$,
\[
\Prob\Big(\sup_{t\in[0,1]} \big|\Hhat{t}{\bm{x};\mathcal{D}_{\mathrm{tr}}} - t\big| > \varepsilon \,\Big|\, \bm{X}=\bm{x},\, D_{\mathrm{tr}} = \mathcal{D}_{\mathrm{tr}}\Big) \to 0.
\]
\end{theorem}

Proof of Theorem~\ref{thm: consistencycal} is provided in Appendix~\ref{app:calibration:consistency}.

\begin{remark}
Theorem~\ref{thm: consistencycal} is stated conditional on the training data.
If Assumption~\ref{ass:weighted_oob_pit} holds for almost every realization $\mathcal{D}_{\mathrm{tr}}$ of the training data, then the guarantee also holds after integrating over the training data: i.e., by bounded convergence, for every $\varepsilon>0$, as $n\to\infty$,
\[
\Prob\Big(\sup_{t\in[0,1]} \big|\Hhat{t}{\bm{x};D_{\mathrm{tr}}} - t\big| > \varepsilon \,\Big|\, \bm{X}=\bm{x}\Big) \to 0.
\]
\end{remark}

\section{Examples with simulated and real data}
\label{sec:examples}

We compare DRF-PI with four prediction interval methods across simulated and real datasets, in each case splitting the non-test data into $\mathcal{D}_{\mathrm{tr}}$, on which the base model $\hat f$ is fit, and $\mathcal{D}_{\mathrm{cal}}$.

\begin{itemize}[leftmargin=*]
  \item \textbf{CQR}: a quantile regression forest \citep[\texttt{grf};][]{athey2019generalized} fit to $(\bm{x}_i, y_i)$ in $\mathcal{D}_{\mathrm{tr}}$
  estimates the $\alpha/2$ and $1-\alpha/2$ conditional quantiles, which are then conformalized using $\mathcal{D}_{\mathrm{cal}}$. CQR does not use the base model $\hat f$.
 \item \textbf{Local}~\citep{lei2018distribution}: a \texttt{grf} regression forest is fit on $\mathcal{D}_{\mathrm{tr}}$ to predict the absolute residual $|y_i - \hat f(\bm{x}_i)|$ from $\bm{x}_i$. Its prediction $\hat\sigma(\bm{x})$ estimates the typical size of the error at $\bm{x}$.
 The interval is $\hat f(\bm{x}) \pm \hat q\,\hat\sigma(\bm{x})$, where $\hat q$ is the conformal quantile of $|y_i - \hat f(\bm{x}_i)| / \hat\sigma(\bm{x}_i)$ over $\mathcal{D}_{\mathrm{cal}}$.
 \item \textbf{RLCP}~\citep{hore2025conformal}: randomly-localized conformal prediction weights the absolute residuals $|y_i - \hat f(\bm{x}_i)|$ by their proximity in covariate space to a random point $\tilde{\bm{x}} \sim N(\bm{x}, h^2 I)$ (using a Gaussian kernel) drawn near the test point $\bm{x}$. 
  Then it takes a weighted conformal quantile $\hat q(\bm{x})$ of the scores, with the test point included.
  The interval is $\hat f(\bm{x}) \pm \hat q(\bm{x})$.
  We choose the bandwidth $h$ at which the effective sample size of the kernel weights on $\mathcal{D}_{\mathrm{tr}}$ equals $\sqrt{n_{\mathrm{tr}}}$.
  RLCP's interval is infinite when too little kernel weight falls on the calibration points; we consider such intervals to be covering, and compute average width using the finite intervals only. We report the frequency of infinite intervals.
  \item \textbf{TabPFN}~\citep{hollmann2025accurate}: TabPFN (version 3.5) is fit to the calibration residuals $\{(\bm{x}_i, y_i - \hat f(\bm{x}_i))\}_{i \in \mathcal{D}_{\mathrm{cal}}}$; its predicted $\alpha/2$ and $1-\alpha/2$ quantiles of the residual at $\bm{x}$ are added to $\hat f(\bm{x})$. 
  This is the DRF-PI pipeline with TabPFN in place of DRF, and without the widening step, which requires weights that TabPFN does not provide. 
\end{itemize}

\textbf{Summary of results.} Every method achieves close to or above nominal marginal coverage; the methods differ in how coverage and width vary across test points, and they differ most where the base model is least accurate.
Broadly, DRF-PI covers more reliably across test points than the conformal baselines, while producing narrower intervals where the base model is accurate.
CQR, which models $Y$ directly, adapts least: its intervals tend to be wide, yet it often undercovers in the hardest regions.
Local adapts its width, but its intervals are symmetric around $\hat f(\bm{x})$, and it undercovers where the base model is least accurate, for example, in the minority group of the Two-Group design.
RLCP needs a single bandwidth that adequately localizes everywhere in covariate space, but does not become too local (and therefore have infinite width). This is reflected in our examples: its widths change little across covariate space and it undercovers in some regions, yet some of its intervals are still infinite (typically under 10\%, but up to about 20\% in some bins in some datasets).
TabPFN, fit to the residuals, is the strongest comparator: on the OpenML datasets it covers about as well as DRF-PI with narrower intervals, but it has no coverage guarantee, or mechanism for interpretability.

\textbf{Experiment details.} Forests (DRF, and the \texttt{grf} forests used by CQR and Local) use $2{,}000$ trees, honest splitting, a minimum node size of $5$, and a random $80\%$ of the data for each tree. TabPFN uses the package defaults, except where otherwise stated. 
When the base model is the lasso, we use \texttt{cv.glmnet}~\citep{glmnet} with $\lambda_{\min}$.

\textbf{Assessment.} We divide the test points into bins of the covariate space. For each bin, we average coverage over runs, and we say a method undercovers there if this average is more than $1.96$ standard errors (over runs) below $0.90$.
Within-group coverage is computed exactly from the true conditional distribution in simulations, and as the fraction of covered test responses on real data.

\subsection{Simulated data}
\label{sec:simulations}

Our simulations are designed as follows. 
In every setting, $X \sim N(0, I_{10})$ and $\varepsilon \sim N(0,1)$. 
In each of $50$ runs, we draw $300$ training, $300$ calibration and $5{,}000$ test observations.
\begin{itemize}[leftmargin=*]
  \item \textbf{Two-Group}: $Y = \sum_{j=1}^{5} X_j + 0.5\,\varepsilon$ if $X_1 \le 1$, and $Y = \sum_{j=6}^{10} X_j + 0.5\,\varepsilon$ otherwise.
  \item \textbf{Heteroscedastic}: $Y = 2X_1 + X_2^2 + (0.5 + |X_1|)\,\varepsilon$.
  \item \textbf{Nonlinear}: $Y = \sin(2X_1) + X_2^2 + X_1X_2 + 0.5\,\varepsilon$.
\end{itemize}

\begin{figure}[H]
  \centering
  \includegraphics[width=\textwidth]{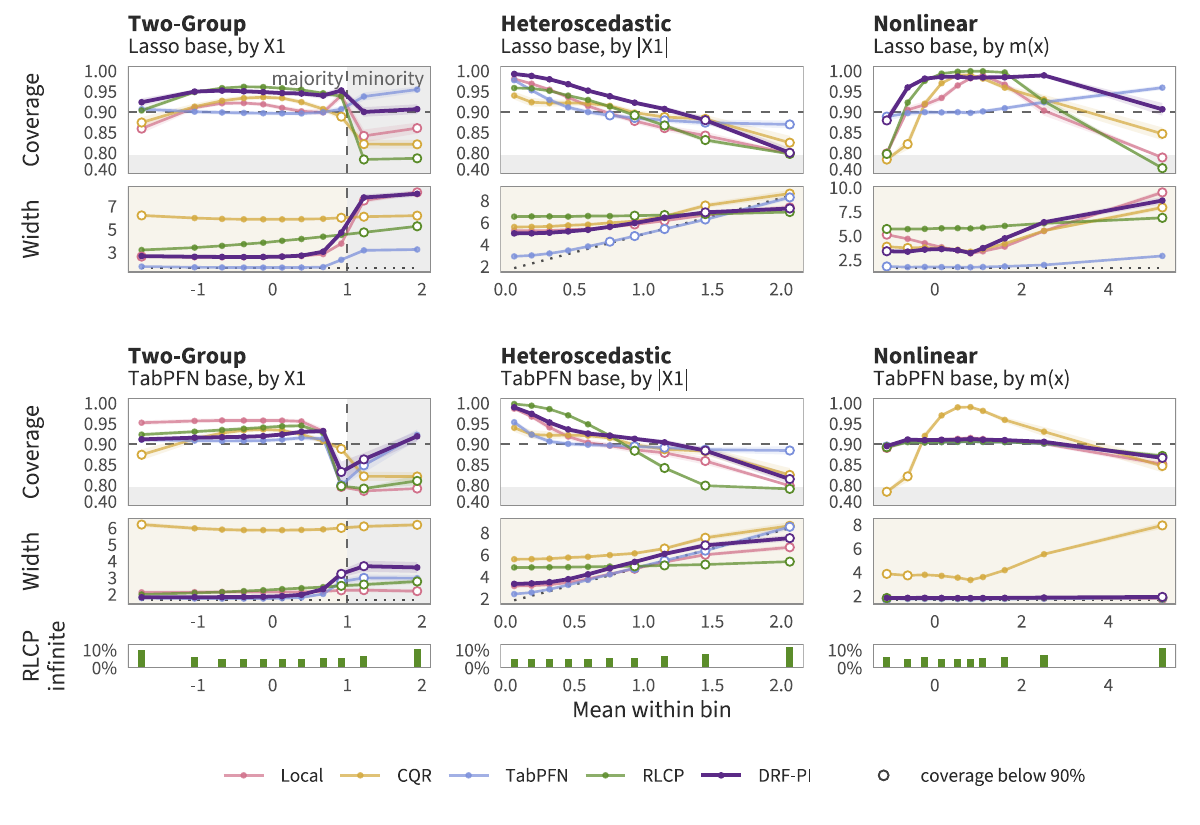}
\caption{\textbf{Conditional coverage and width of $90\%$ intervals in three simulation settings}, with a lasso (upper two rows) or TabPFN (lower two rows) base model; $n_{\mathrm{train}} = n_{\mathrm{cal}} = 300$, $n_{\mathrm{test}} = 5{,}000$.
Coverage is computed exactly at each test point and averaged within bins of $X_1$ (Two-Group), $|X_1|$ (Heteroscedastic) or $m(x)$ (Nonlinear); bins are deciles, except that the Two-Group's are chosen so that no bin mixes the two groups.
Open circles show coverage more than 1.96 standard errors below 90\%.
The coverage axis is compressed below $0.80$ (grey). 
}
  \label{fig:sim-binned}
\end{figure}

We compare performance across two base learners: (1) lasso linear regression and (2) TabPFN (which also serves as an interval method when fit to residuals). 
CQR does not use a base learner, so its results are the same for both. 
A more accurate base learner leaves less structure in its residuals for the interval methods to exploit.
This is reflected in Figure~\ref{fig:sim-binned}: the interval methods differ most in regions where the base learner is less accurate, exactly where achieving good coverage without unnecessarily wide intervals is most important.

\subsection{OpenML benchmarks}
\label{sec:openml}

We next turn to data from the OpenML-CTR23 benchmark suite~\citep{fischer2023openml}.
We use datasets with at most $10{,}000$ observations, excluding \texttt{forest\_fires}, whose response (burned area) is zero for nearly half of the observations.
This leaves $19$ datasets with $649$ to $10{,}000$ observations and $5$ to $116$ features, after one-hot encoding of categorical features; missing feature values were imputed with the training-set means.
For each dataset, we make $50$ random training/calibration/test splits (40\%/40\%/20\%) and apply every method with a lasso base model.
To assess performance, we group test points into deciles of the lasso prediction and measure coverage and width in each bin.
Figure~\ref{fig:openml-main} shows six datasets, and the remainder are in Appendix~\ref{app:more_openml}.
As before, every method has marginal coverage close to or above $90\%$ on every dataset, but they differ across deciles of the lasso prediction.

\begin{figure}[H]
  \centering
  \includegraphics[width=\textwidth]{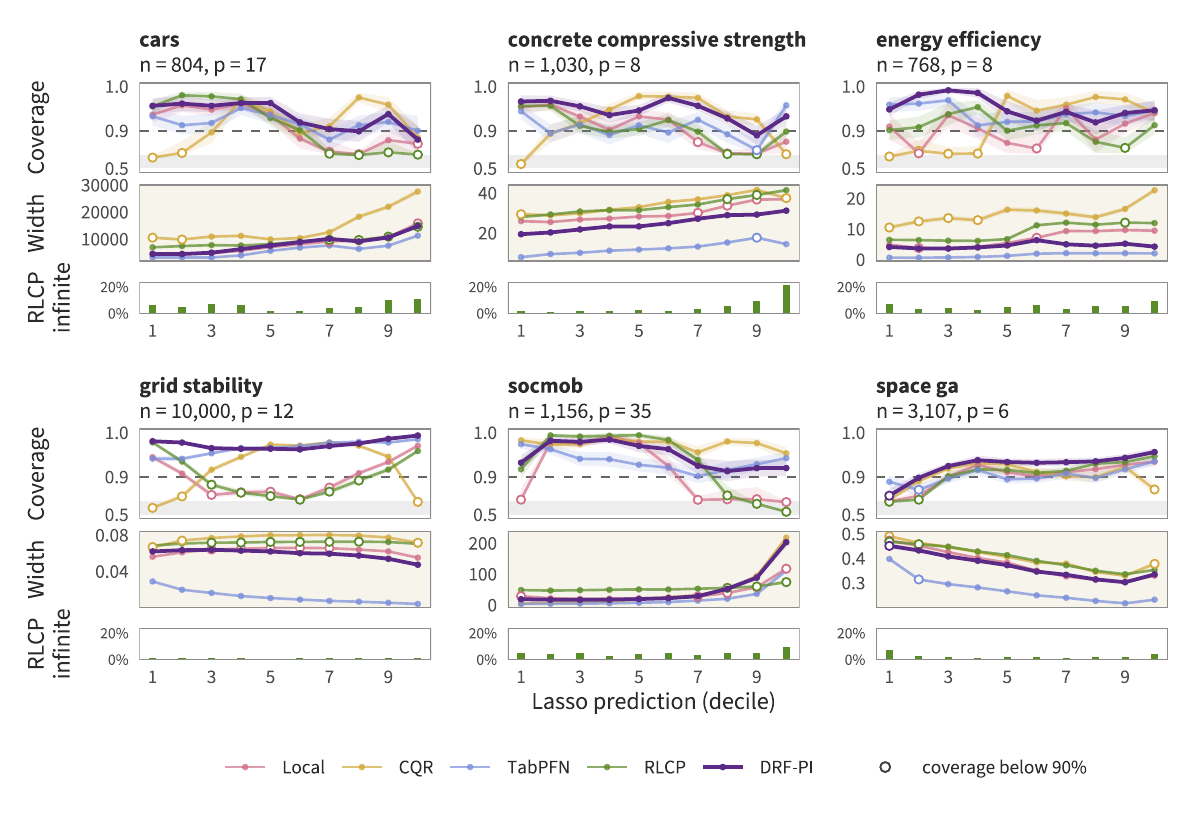}
    \caption{\textbf{Coverage and width of nominal $90\%$ prediction intervals on OpenML datasets} across 50 random splits, with a lasso base model.
    Test points are binned by deciles of the lasso prediction. 
    Coverage is the fraction of test responses inside their intervals and width is the mean.
    Bands show $\pm 1.96$ standard errors.
    Open circles show coverage more than 1.96 standard errors below 90\%.
    Below $0.85$, the coverage axis is compressed (grey band).
    More in Appendix~\ref{app:more_openml}.}
  \label{fig:openml-main}
\end{figure}

\section{A high-dimensional example with real data}
\label{sec:tcga}

Finally, we consider a high-dimensional example from The Cancer Genome Atlas (TCGA)~\citep{weinstein2013cancer}, specifically the Pan-Cancer Atlas~\citep{hoadley2018cell}, obtained through the UCSC Xena platform~\citep{goldman2020visualizing}.
Our goal is to predict the expression of the gene
\textit{MLH1} from the expression of the other $p = 16{,}334$ genes with no missing values.
We use batch-corrected RNA-sequencing expression values\footnote{RSEM, on the $\log_2(x+1)$ scale} for $n = 9{,}701$ primary tumors spanning $32$ cancer types.

\textit{MLH1} is involved in repairing errors in DNA, and though its typical expression is similar across  cancer types~\citep{uhlen2017pathology, hpa_mlh1}, its expression is near zero in a subset of tumors, particularly among colorectal, endometrial and gastric cancers~\citep{kane1997methylation, cancer2012comprehensive, tcga2013endometrial, tcga2014gastric}.
We therefore expect that prediction intervals that are unaware of the cancer type may cover some types better than others.
This makes the dataset a useful benchmark: we treat the cancer type as unknown (withhold knowledge of cancer type) when fitting the base model and constructing the prediction intervals, and we study coverage and interval width within cancer types.
As a benchmark \textit{with access} to this information, we compare to Mondrian conformal prediction~\citep{vovk2005algorithmic}, which applies split conformal prediction separately within each cancer type~\citep[Section~4]{vovk2012conditional}.

We split the tumors at random into training (40\%), calibration (40\%), and test (20\%) sets.
As our base model, we fit a lasso linear regression on the training set, a standard choice for high-dimensional gene expression data.
We then compare the prediction interval methods described in Section~\ref{sec:examples}.
Because TabPFN subsamples features within each ensemble member (768 genes each), we use $22$ ensemble members rather than the default $8$, so that together they cover all $16{,}334$ genes.

\begin{figure}[H]
  \centering
  \includegraphics[width=\textwidth]{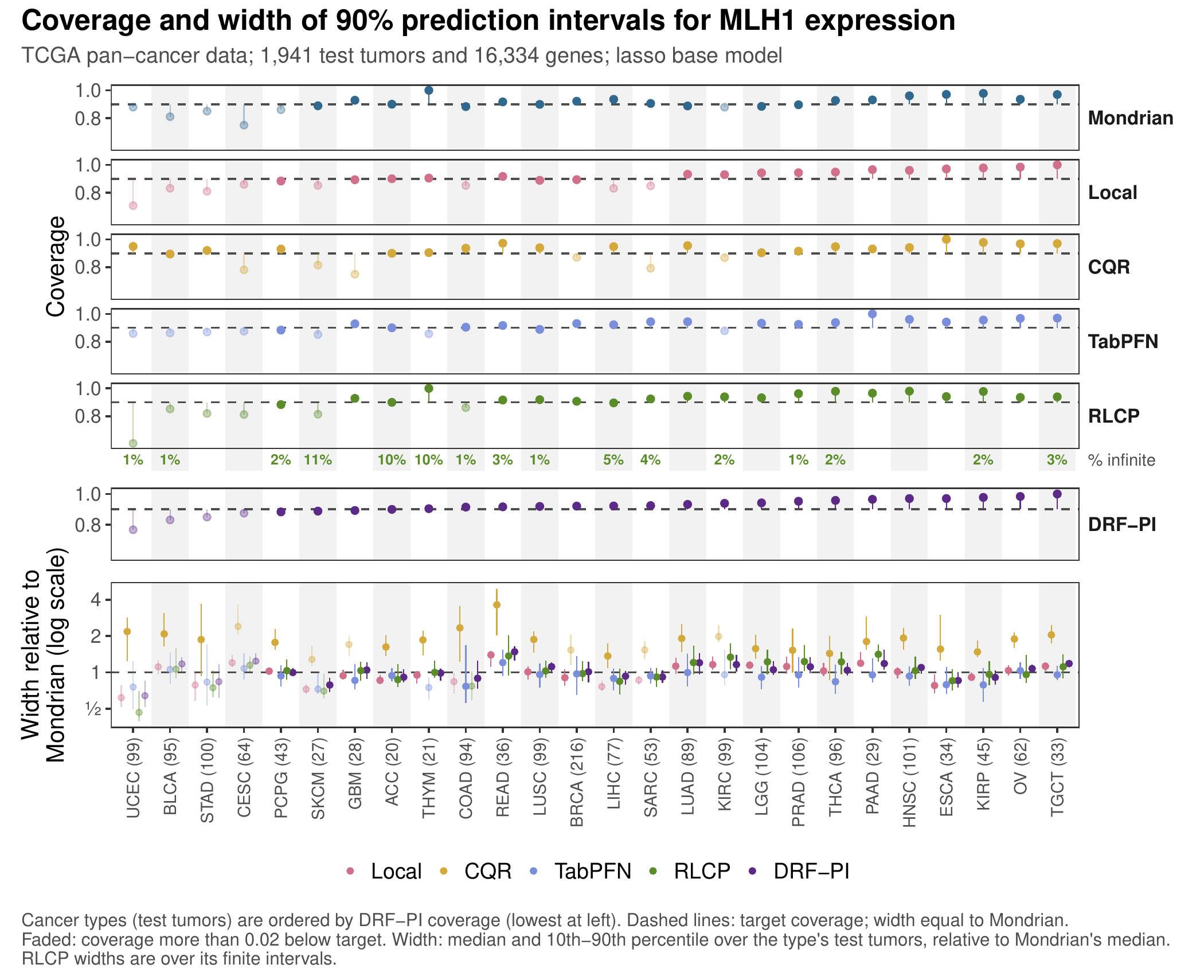}
  \caption{\textbf{Coverage and width of $90\%$ prediction intervals for \textit{MLH1} expression.} Types are labeled by TCGA study code (Table~\ref{tab:tcga_codes}), with the number of test tumors in parentheses, and are ordered by the coverage of DRF-PI.
    Top: coverage. Bottom: interval width relative to Mondrian.
}
  \label{fig:mlh1}
\end{figure}

Figure~\ref{fig:mlh1} shows coverage and interval width for the 26 cancer types with at least 20 test tumors (abbreviations in Appendix~\ref{app:tcga}, Table~\ref{tab:tcga_codes}).
Without access to cancer type labels, DRF-PI achieves coverage and interval widths comparable to those of Mondrian conformal prediction.
DRF-PI undercovers (coverage more than $0.02$ below $90\%$) in 4 types: UCEC ($0.77$), BLCA ($0.83$), STAD ($0.85$) and CESC ($0.875$).
Mondrian itself falls short in 6 types (lowest CESC, $0.75$).
CQR likewise undercovers in 6 types and is consistently wide; TabPFN has slightly shorter intervals but undercovers in 7 types; Local undercovers in 8. 
RLCP undercovers in 6 types, and about $10\%$ of its intervals are infinite in 3 types (SKCM, ACC, THYM).

\begin{figure}[H]
  \centering
  \includegraphics[width=\textwidth]{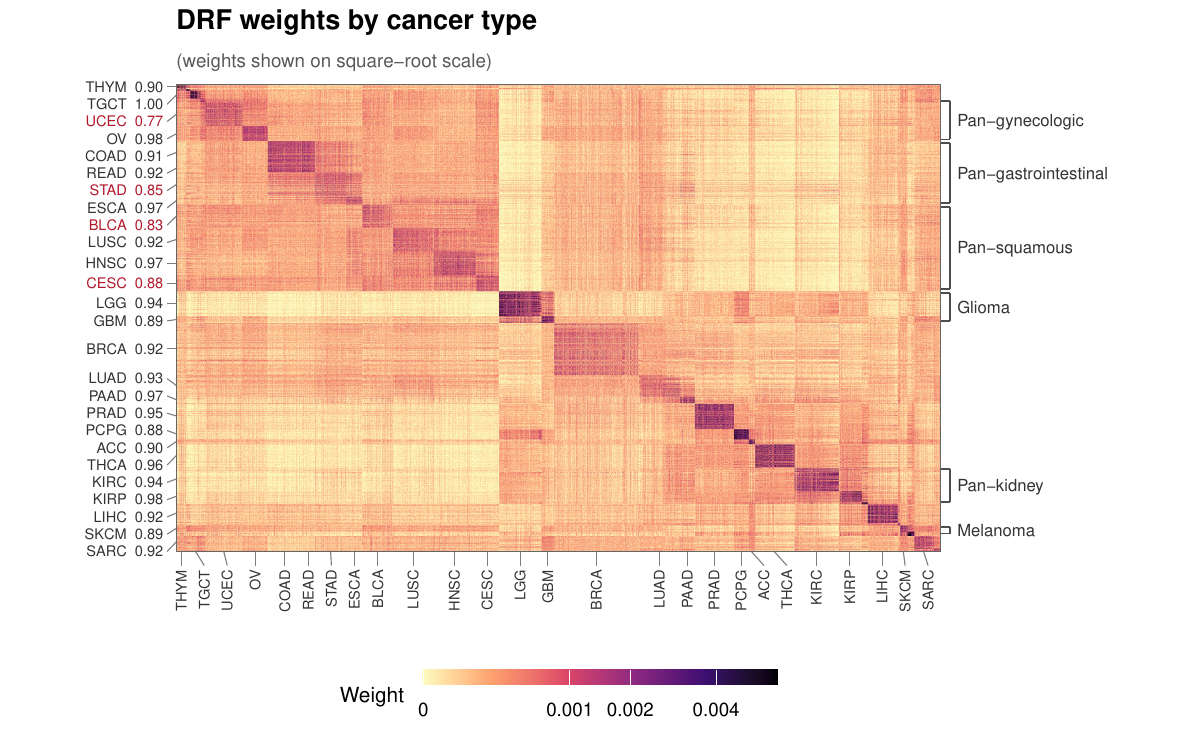}
  \caption{\textbf{DRF weights are enriched for calibration tumors of the same cancer type.}
  Rows are the test tumors and columns the calibration tumors, both grouped by cancer type, with types ordered by hierarchical clustering of the weights.
  Darker cells are larger weights (square-root scale).
  The dark diagonal blocks show heavy weight on same-type tumors, and the off-diagonal blocks show weight on related types.
  Types with at least 20 test tumors are labeled by TCGA study code (Table~\ref{tab:tcga_codes}); the row labels also give the DRF-PI coverage of each type's test tumors, in red where it is at least $0.02$ below $90\%$, as in Figure~\ref{fig:mlh1}.
  Brackets on the right mark groups of related types: the four organ-system groups of the TCGA Pan-Cancer Atlas~\citep{hoadley2018cell}, the TCGA diffuse glioma cohort~\citep{ceccarelli2016molecular}, and the two melanomas (SKCM and UVM). 
  }
  \label{fig:tcga_weights}
\end{figure}

The DRF weights further reveal how DRF-PI adapts to the data, shedding light on the underlying heterogeneity across cancer types.
As shown in Figure~\ref{fig:tcga_weights}, the DRF uses shared gene expression patterns to upweight calibration tumors from the same and related cancer types.
For example, the DRF weights group together gastrointestinal tumors (COAD, READ, STAD, ESCA), with colon and rectal tumors most strongly linked; squamous cancers (BLCA, LUSC, HNSC, CESC); gynecologic cancers (UCEC, OV); clear cell and papillary renal carcinoma; and lower-grade glioma and glioblastoma.
These groups largely coincide with the organ-system groups of the TCGA Pan-Cancer Atlas~\citep{hoadley2018cell} and the TCGA diffuse glioma cohort~\citep{ceccarelli2016molecular}.

\section{Discussion}
\label{sec:discussion}

When a base model’s errors are heterogeneous across the covariate space, prediction intervals can achieve nominal marginal coverage while systematically undercovering in regions where the model is least reliable.
Rather than aim for marginal coverage, DRF-PI targets conditional coverage, which it achieves asymptotically at each test point.
Extensive experiments on simulated and real data demonstrate its effectiveness in finite samples: DRF-PI generally achieves more reliable coverage across test points than conformal baselines, even with only a few hundred calibration observations.
Beyond constructing prediction intervals, DRF-PI offers interpretable diagnostics: the DRF weights can be used to identify regions of the covariate space where the base model is unreliable, informing targeted data collection and model improvement.

Several promising directions for future work remain. 
One that warrants further investigation is the use of learned forest weights to better understand the sources of predictive uncertainty and identify subpopulations for which a model is unreliable. 
As illustrated in Section \ref{sec:method:more:uses}, insights into the heterogeneity underlying predictive uncertainty could guide targeted data collection and model improvement. 
The current local recalibration procedure only widens prediction intervals to preserve asymptotic conditional coverage.
Investigating when and how prediction intervals can be shortened in regions of overcoverage, while retaining the same coverage guarantees, could further improve the efficiency of DRF-PI.
Another natural direction, given the ability of DRFs to accommodate multivariate distributions, is to extend our approach to jointly quantify predictive uncertainty across multiple responses or competing predictive models.

\textbf{Data and code availability.} Code to download data and reproduce these studies is at \href{https://github.com/erincr/drfpi-benchmark}{https://github.com/erincr/drfpi-benchmark}.

\textbf{AI usage statement.} Claude and ChatGPT were used to refine the text and verify proofs; Claude was additionally used to support software development and data visualization and to strengthen Theorem \ref{thm: consistencycal}.

\textbf{Acknowledgements.} The authors thank Liza Levina for her helpful comments on an earlier draft of this manuscript. S.P. gratefully acknowledges support from NSF CAREER Award DMS-2337882.
{\small
\bibliographystyle{plainnat}
\bibliography{bibfile}
}

\appendix

\section{Proofs}

\subsection{Proof of Lemma \ref{lem: Cevid}}
\label{app:Cevid}

\begin{proof}
Conditioned on training data $D_{\mathrm{tr}} = \mathcal{D}_{\mathrm{tr}}$, the residual-covariate pairs $(R_1, \mathbf{X}_1), \ldots (R_n, \mathbf{X}_n) $ are i.i.d, since the training and calibration observations are i.i.d.
Then, under Assumptions \ref{dataass1}-\ref{dataass2} and \ref{forestass1}--\ref{forestass5}, Corollary 5 in \cite{DRF-paper} implies that at every continuity point $r$ of $\Ftrue{\cdot}{\bm{x};\mathcal{D}_{\mathrm{tr}}}$ and for any $\varepsilon > 0$, as $n\to \infty$
$$\Prob(|\Fhat{r}{\bm{x}, \mathcal{D}_{\mathrm{tr}}}-\Ftrue{r}{\bm{x}, D_{\mathrm{tr}} =\mathcal{D}_{\mathrm{tr}}}| > \varepsilon \mid \bm{X}=\bm{x}, D_{\mathrm{tr}} = \mathcal{D}_{\mathrm{tr}}) \to 0.$$
\end{proof}

\subsection{Proof of Lemma \ref{lem:residual-quantile}}
\label{app:res-quantile}

\begin{proof}
(a) For every $r\in\mathbb{R}$,
\begin{align*}
\mathbb{F}(r\mid\bm{x};\mathcal{D}_{\mathrm{tr}}) &=\mathbb P\big(Y-\hat f(\bm{x})\le r \mid \bm X=\bm{x},D_{\mathrm{tr}} = \mathcal{D}_{\mathrm{tr}}\big)\\
&=\mathbb P\big(Y\le r+\hat f(\bm{x}) \mid \bm X=\bm{x},D_{\mathrm{tr}} = \mathcal{D}_{\mathrm{tr}}\big)=F_Y\big(r+\hat f(\bm{x})\mid\bm{x}\big),
\end{align*}
where the last equality uses that $\hat f(\bm{x})$ is fixed given $D_{\mathrm{tr}} = \mathcal{D}_{\mathrm{tr}}$
and that the test point is independent of training data $D_{\mathrm{tr}}$.

(b) By (a), $\{r : \mathbb{F}(r\mid\bm{x};\mathcal{D}_{\mathrm{tr}}) \ge \tau\}
= \{s : F_Y(s\mid\bm{x}) \ge \tau\} - \hat f(\bm{x})$, which gives 
$ \Qtrue{\tau}{\bm{x};\mathcal{D}_{\mathrm{tr}}} = Q_Y(\tau\mid\bm{x}) - \hat f(\bm{x}).$
\end{proof}

\subsection{Proof of Proposition \ref{prop:Quantileconsistency}}
\label{app:consistency:quantile}

\begin{proof}
\noindent\textbf{Proof of part (a)}. \quad 
The convergence in Lemma \ref{lem: Cevid} can be equivalently characterized in terms of a metric $d$ that metrizes weak convergence, such as the Prohorov metric or the MMD metric with a Gaussian kernel, and is thus equivalent to, for every $\varepsilon > 0$,
\begin{align}\label{eq:Fhatinprobability2}
    \Prob(d(\Fhat{\cdot}{\bm{x};\mathcal{D}_{\mathrm{tr}}},\Ftrue{\cdot}{\bm{x};\mathcal{D}_{\mathrm{tr}}}) > \varepsilon \mid \bm{X}= \bm{x}, D_{\mathrm{tr}} = \mathcal{D}_{\mathrm{tr}}) \to 0.
\end{align}

We now make use of Lemma 21.2 of \cite{vanderVaart} showing that \eqref{eq:Fhatinprobability2} implies that $\Qhat{\cdot}{\bm{x};\mathcal{D}_{\mathrm{tr}}}$ converges at all continuity points. 
We first pass from convergence in probability to a.s. convergence, by considering subsequences of subsequences.
That is, with \eqref{eq:Fhatinprobability2}, it is possible to find for any subsequence $n(k)$ another subsequence $n(k(\ell))$, such that conditional on $\bm{X}= \bm{x}, D_{\mathrm{tr}} = \mathcal{D}_{\mathrm{tr}}$,
$$
d(\hat{\mathbb{F}}_{n(k(\ell))}(\cdot \mid \bm{x};\mathcal{D}_{\mathrm{tr}}),\Ftrue{\cdot}{\bm{x};\mathcal{D}_{\mathrm{tr}}}) \to 0, \text{ almost surely, }
$$
on a set $\mathcal{A}$ with $\Prob(\mathcal{A} \mid \bm{X}= \bm{x}, D_{\mathrm{tr}} = \mathcal{D}_{\mathrm{tr}})=1$. 
On this set, Lemma 21.2 of \cite{vanderVaart} implies that for all continuity points $\tau$, 
$$\hat{\mathbb{Q}}_{n(k(\ell))}(\tau\mid \bm{x},\mathcal{D}_{\mathrm{tr}}) \to \Qtrue{\tau}{\bm{x};\mathcal{D}_{\mathrm{tr}}}.$$ 
Thus, we find for any sequence a subsequence where the desired convergence holds almost surely, which implies the claim in (a).

\smallskip
\noindent\textbf{Proof of part (b)}. \quad Since $F_Y(\cdot\mid\bm{x})$ is strictly increasing, the true conditional CDF
$\Ftrue{\cdot}{\bm{x};\mathcal{D}_{\mathrm{tr}}}$
is strictly increasing. Consequently, the true conditional quantile function
$\tau\mapsto\Qtrue{\tau}{\bm{x};\mathcal{D}_{\mathrm{tr}}}$
is continuous on $(0,1)$.

Now, fix $\delta\in(0,1/2)$ and $\varepsilon>0$.
Since the true conditional quantile function is
continuous on the compact interval $[\delta,1-\delta]$,
it is uniformly continuous on this interval.
Hence, for $K$ sufficiently large, consider the
equally spaced grid
\[
    \delta=\tau_1<\ldots<\tau_K=1-\delta,
\]
such that, for all $j=2,\ldots,K$,
\[
    \left|
    \Qtrue{\tau_{j-1}}{\bm{x};\mathcal{D}_{\mathrm{tr}}}
    -\Qtrue{\tau_j}{\bm{x};\mathcal{D}_{\mathrm{tr}}}
    \right|
    \leq \frac{\varepsilon}{2}.
\]

Thus, for any $\tau\in[\delta,1-\delta]$, choose $j$
such that $\tau_{j-1}\leq\tau\leq\tau_j$.
Using monotonicity, we have
\begin{align*}
    \Qhat{\tau}{\bm{x};\mathcal{D}_{\mathrm{tr}}}
    -\Qtrue{\tau}{\bm{x};\mathcal{D}_{\mathrm{tr}}}
    &\leq
    \Qhat{\tau_j}{\bm{x};\mathcal{D}_{\mathrm{tr}}}
    -\Qtrue{\tau_{j-1}}{\bm{x};\mathcal{D}_{\mathrm{tr}}}\\
    &\leq
    \Qhat{\tau_j}{\bm{x};\mathcal{D}_{\mathrm{tr}}}
    -\Qtrue{\tau_j}{\bm{x};\mathcal{D}_{\mathrm{tr}}}
    +\frac{\varepsilon}{2},
\end{align*}
and similarly,
\begin{align*}
    \Qtrue{\tau}{\bm{x};\mathcal{D}_{\mathrm{tr}}}
    -\Qhat{\tau}{\bm{x};\mathcal{D}_{\mathrm{tr}}}
    &\leq
    \Qtrue{\tau_j}{\bm{x};\mathcal{D}_{\mathrm{tr}}}
    -\Qhat{\tau_{j-1}}{\bm{x};\mathcal{D}_{\mathrm{tr}}}\\
    &\leq
    \Qtrue{\tau_{j-1}}{\bm{x};\mathcal{D}_{\mathrm{tr}}}
    -\Qhat{\tau_{j-1}}{\bm{x};\mathcal{D}_{\mathrm{tr}}}
    +\frac{\varepsilon}{2}.
\end{align*}

Since the above inequalities hold for every
$\tau\in[\delta,1-\delta]$, combining them yields
\begin{align*}
    &\sup_{\tau\in[\delta,1-\delta]}
    \left|
    \Qhat{\tau}{\bm{x};\mathcal{D}_{\mathrm{tr}}}
    -\Qtrue{\tau}{\bm{x};\mathcal{D}_{\mathrm{tr}}}
    \right|\leq
    \max_{1\leq j\leq K}
    \left|
    \Qhat{\tau_j}{\bm{x};\mathcal{D}_{\mathrm{tr}}}
    -\Qtrue{\tau_j}{\bm{x};\mathcal{D}_{\mathrm{tr}}}
    \right|
    +\frac{\varepsilon}{2}.
\end{align*}

Since the true conditional quantile function is
continuous on $(0,1)$ and
$[\delta,1-\delta]\subset(0,1)$, every grid point
$\tau_j$, $j=1,\ldots,K$, is a continuity point of
the true conditional quantile function.

Finally, by the union bound,
\begin{align*}
    &\Prob\left(
    \sup_{\tau\in[\delta,1-\delta]}
    \left|
    \Qhat{\tau}{\bm{x};\mathcal{D}_{\mathrm{tr}}}
    -\Qtrue{\tau}{\bm{x};\mathcal{D}_{\mathrm{tr}}}
    \right|>\varepsilon
    \mid\bm{X}=\bm{x},
    D_{\mathrm{tr}}=\mathcal{D}_{\mathrm{tr}}
    \right)\\
    &\quad\leq
    \sum_{j=1}^{K}
    \Prob\left(
    \left|
    \Qhat{\tau_j}{\bm{x};\mathcal{D}_{\mathrm{tr}}}
    -\Qtrue{\tau_j}{\bm{x};\mathcal{D}_{\mathrm{tr}}}
    \right|>\frac{\varepsilon}{2}
    \mid\bm{X}=\bm{x},
    D_{\mathrm{tr}}=\mathcal{D}_{\mathrm{tr}}
    \right)\to 0,
\end{align*}
where the last step follows from part (a) and the fact
that $K$ and the grid points $\tau_1,\ldots,\tau_K$
are fixed and independent of $n$.
Since $\varepsilon>0$ and $\delta\in(0,1/2)$ were
arbitrary, this establishes the desired uniform
convergence result.
\end{proof}

\subsection{Proof of Theorem \ref{thm: asymptotic cov}}
\label{app:thm:cov}

\begin{proof}
\noindent\textbf{Proof of part (a)}. \quad  
We first note that, since $y\mapsto F_Y(y\mid\bm{x})$ is strictly increasing, the conditional quantile function
$\tau\mapsto Q_Y(\tau\mid\bm{x})$ is continuous on $(0,1)$.
Moreover, by Lemma~\ref{lem:residual-quantile}(b),
\[
    \Qtrue{\tau}{\bm{x};\mathcal{D}_{\mathrm{tr}}}
    =Q_Y(\tau\mid\bm{x})-\hat f(\bm{x}).
\]
Consequently, the true conditional residual quantile
function
$\tau\mapsto\Qtrue{\tau}{\bm{x};\mathcal{D}_{\mathrm{tr}}}$
is also continuous on $(0,1)$.

By quantile consistency at continuity points (Proposition \ref{prop:Quantileconsistency}(a)), continuity of $F_Y(\cdot\mid\bm{x})$, and the continuous mapping theorem, for $\tau\in\{\alpha/2,1-\alpha/2\}$, it holds that
\begin{equation}
F_Y\big(\hat f(\bm{x})+\Qhat{\tau}{\bm{x};\mathcal{D}_{\mathrm{tr}}}\mid\bm{x}\big)
\stackrel{p}{\to} F_Y\big(\hat f(\bm{x})+ \Qtrue{\tau}{\bm{x};\mathcal{D}_{\mathrm{tr}}} \mid\bm{x}\big)
\label{eqn: CMT}
\end{equation}
as $n\to\infty$.

Now, applying Lemma \ref{lem:residual-quantile}(b), which gives
\[
\Qtrue{\tau}{\bm{x};\mathcal{D}_{\mathrm{tr}}}=Q_Y(\tau\mid\bm{x})-\hat f(\bm{x}),
\]
we note that
\begin{equation}
F_Y\big(\hat f(\bm{x})+ \Qtrue{\tau}{\bm{x};\mathcal{D}_{\mathrm{tr}}} \mid\bm{x}\big)= F_Y\big(Q_Y(\tau\mid\bm{x})\mid\bm{x}\big)=\tau.
\label{eqn: limitpt}
\end{equation}

Combining \eqref{eqn: CMT} with \eqref{eqn: limitpt} yields
\[
F_Y\big(\hat f(\bm{x})+\Qhat{\tau}{\bm{x};\mathcal{D}_{\mathrm{tr}}}\mid\bm{x}\big) \stackrel{p}{\to} \tau,
\]
as $n\to\infty$.

Finally, since the test point is independent of $(\mathcal{D}_{\mathrm{tr}},\mathcal{D}_{\mathrm{cal}})$, and 
$F_Y(\cdot\mid\bm{x})$ is continuous, it holds that
\begin{align*}
&\mathbb P\big(Y\in\hat C_{1-\alpha}(\bm{x})\mid\bm X=\bm{x},D_{\mathrm{tr}}=\mathcal{D}_{\mathrm{tr}}\big)\\
&=\mathbb E\Big[F_Y\big(\hat f(\bm{x})+\Qhat{1-\alpha/2}{\bm{x};\mathcal{D}_{\mathrm{tr}}}\mid\bm{x}\big)
-F_Y\big(\hat f(\bm{x})+\Qhat{\alpha/2}{\bm{x};\mathcal{D}_{\mathrm{tr}}}\mid\bm{x}\big)
\,\Big|\,\bm X=\bm{x}, D_{\mathrm{tr}}=\mathcal{D}_{\mathrm{tr}}\Big]\\
&\to\Big(1-\frac{\alpha}{2}\Big)-\frac{\alpha}{2}=1-\alpha,
\end{align*}
where the expectation in the second display is over $\mathcal{D}_{\mathrm{cal}}$, and the limit in the last display holds because the
integrand is bounded and converges in probability.

Taking expectations over $\mathcal{D}_{\mathrm{tr}}$
\[
\mathbb P\big(Y\in\hat C_{1-\alpha}(\bm{x})\mid\bm X=\bm{x}\big)
=\mathbb E\Big[\mathbb P\big(Y\in\hat C_{1-\alpha}(\bm{x})\mid\bm X=\bm{x},D_{\mathrm{tr}}=\mathcal{D}_{\mathrm{tr}}\big) \mid \bm X=\bm{x}\Big]
\to 1-\alpha,
\]
by bounded convergence.

\noindent\textbf{Proof of part (b)}. \quad 
Since $\hat C_{1-\alpha}(\bm{x})\subseteq \tilde C_{1-\alpha}(\bm{x})$
by construction, we have
\[
\mathbb P\big(Y\in\tilde C_{1-\alpha}(\bm{x})\mid \bm X=\bm{x}\big)
\geq
\mathbb P\big(Y\in\hat C_{1-\alpha}(\bm{x})\mid \bm X=\bm{x}\big).
\]
Taking the limit inferior on both sides and applying
the result from (a) yields
\[
\liminf_{n\to\infty}
\mathbb P\big(Y\in\tilde C_{1-\alpha}(\bm{x})\mid \bm X=\bm{x}\big)
\geq 1-\alpha.
\]

\end{proof}

\subsection{Proof of Theorem \ref{thm: asymptotic cov unif}}
\label{app:thm:cov:unif}

\begin{proof}
\noindent{\textbf{Proof of (a)}.} \quad 
Fix $\alpha_0\in(0,1)$ and let $ \mathcal T_{\alpha_0}= [\alpha_0/2,1-\alpha_0/2]$.
Note that, for every $\alpha\in[\alpha_0,1)$,
both $\alpha/2$ and $1-\alpha/2$ belong to
$\mathcal T_{\alpha_0}$.

Define the modulus of continuity of
$F_Y(\cdot\mid\bm{x})$ as
$ \omega_{\bm{x}}(\varepsilon)=\sup_{|s-t|\leq\varepsilon} |F_Y(s\mid\bm{x})-F_Y(t\mid\bm{x})|$.
Since every continuous CDF is uniformly continuous,
we have $\omega_{\bm{x}}(\varepsilon)\to 0$
as $\varepsilon\downarrow 0$.

Let
\[
    \delta_n(\bm{x};\mathcal{D}_{\mathrm{tr}})
    =\sup_{\tau\in\mathcal T_{\alpha_0}}
    \big|
    \Qhat{\tau}{\bm{x};\mathcal{D}_{\mathrm{tr}}}
    -\Qtrue{\tau}{\bm{x};\mathcal{D}_{\mathrm{tr}}}
    \big|.
\]
Since
$F_Y\big(\hat f(\bm{x})
+\Qtrue{\tau}{\bm{x};\mathcal{D}_{\mathrm{tr}}}
\mid\bm{x}\big)=\tau$
for every $\tau\in(0,1)$, we have
\begin{align*}
    \Lambda_n(\bm{x};\mathcal{D}_{\mathrm{tr}})
    &=\sup_{\tau\in\mathcal T_{\alpha_0}}
    \Big|
    F_Y\big(\hat f(\bm{x})
    +\Qhat{\tau}{\bm{x};\mathcal{D}_{\mathrm{tr}}}
    \mid\bm{x}\big)-\tau
    \Big|\\
    &=\sup_{\tau\in\mathcal T_{\alpha_0}}
    \Big|
    F_Y\big(\hat f(\bm{x})
    +\Qhat{\tau}{\bm{x};\mathcal{D}_{\mathrm{tr}}}
    \mid\bm{x}\big)
    -F_Y\big(\hat f(\bm{x})
    +\Qtrue{\tau}{\bm{x};\mathcal{D}_{\mathrm{tr}}}
    \mid\bm{x}\big)
    \Big|\\
    &\leq
    \omega_{\bm{x}}\big(
    \delta_n(\bm{x};\mathcal{D}_{\mathrm{tr}})
    \big)\stackrel{p}{\to}0.
\end{align*}
The inequality holds because, for each
$\tau\in\mathcal T_{\alpha_0}$, the two arguments
of $F_Y(\cdot\mid\bm{x})$ differ by at most
$\delta_n(\bm{x};\mathcal{D}_{\mathrm{tr}})$.
For the limit, since
$\mathcal T_{\alpha_0}
=[\alpha_0/2,1-\alpha_0/2]\subset(0,1)$,
Proposition~\ref{prop:Quantileconsistency}(b),
with $\delta=\alpha_0/2$, implies that
$\delta_n(\bm{x};\mathcal{D}_{\mathrm{tr}})
\stackrel{p}{\to}0$
under the conditional law given $\bm X=\bm{x}$
and $D_{\mathrm{tr}}=\mathcal{D}_{\mathrm{tr}}$.
Moreover, $\omega_{\bm{x}}$ is continuous at $0$
with $\omega_{\bm{x}}(0)=0$.
Hence, by the continuous mapping theorem,
$\omega_{\bm{x}}\big(
\delta_n(\bm{x};\mathcal{D}_{\mathrm{tr}})
\big)\stackrel{p}{\to}0$.

As noted in the proof of Theorem \ref{thm: asymptotic cov}(a),
\begin{align*}
    &\mathbb P\big(
    Y\in\hat C_{1-\alpha}(\bm{x})
    \mid\bm X=\bm{x},
    D_{\mathrm{tr}}=\mathcal{D}_{\mathrm{tr}}\big)\\
    &=\mathbb E\Big[
    F_Y\big(\hat f(\bm{x})
    +\Qhat{1-\alpha/2}{\bm{x};\mathcal{D}_{\mathrm{tr}}}
    \mid\bm{x}\big)-
    F_Y\big(\hat f(\bm{x})
    +\Qhat{\alpha/2}{\bm{x};\mathcal{D}_{\mathrm{tr}}}
    \mid\bm{x}\big)
    \,\Big|\,
    \bm X=\bm{x},
    D_{\mathrm{tr}}=\mathcal{D}_{\mathrm{tr}}
    \Big],
\end{align*}
where the expectation is over $\mathcal{D}_{\mathrm{cal}}$.

Subtracting $1-\alpha=(1-\alpha/2)-\alpha/2$
and noting that both $\alpha/2$ and $1-\alpha/2$
belong to $\mathcal T_{\alpha_0}$ for every
$\alpha\in[\alpha_0,1)$, we can bound each endpoint
term by $\Lambda_n(\bm{x};\mathcal{D}_{\mathrm{tr}})$.
Thus, uniformly in $\alpha\in[\alpha_0,1)$,
\begin{align*}
    &\sup_{\alpha\in[\alpha_0,1)}
    \Big|
    \mathbb P\big(
    Y\in\hat C_{1-\alpha}(\bm{x})
    \mid\bm X=\bm{x},
    D_{\mathrm{tr}}=\mathcal{D}_{\mathrm{tr}}
    \big)-(1-\alpha)
    \Big|\\
    &\quad\leq
    2\,\mathbb E\big[
    \Lambda_n(\bm{x};\mathcal{D}_{\mathrm{tr}})
    \,\big|\,
    \bm X=\bm{x},
    D_{\mathrm{tr}}=\mathcal{D}_{\mathrm{tr}}
    \big]\to 0,
\end{align*}
where the last step follows because
$0\leq\Lambda_n(\bm{x};\mathcal{D}_{\mathrm{tr}})\leq 1$
and
$\Lambda_n(\bm{x};\mathcal{D}_{\mathrm{tr}})
\stackrel{p}{\to}0$
under the conditional law.

Finally, taking expectations over
$\mathcal{D}_{\mathrm{tr}}$,
\begin{align*}
    &\sup_{\alpha\in[\alpha_0,1)}
    \Big|
    \mathbb P\big(
    Y\in\hat C_{1-\alpha}(\bm{x})
    \mid\bm X=\bm{x}\big)-(1-\alpha)
    \Big|\\
    &\leq\mathbb E\Big[
    \sup_{\alpha\in[\alpha_0,1)}
    \Big|
    \mathbb P\big(
    Y\in\hat C_{1-\alpha}(\bm{x})
    \mid\bm X=\bm{x},D_{\mathrm{tr}}
    \big)-(1-\alpha)
    \Big|
    \,\Big|\,\bm X=\bm{x}
    \Big]\to 0,
\end{align*}
by bounded convergence.

\noindent{\textbf{Proof of (b)}.} \quad 
Note, since $\hat C_{1-\alpha}(\bm{x})\subseteq \tilde C_{1-\alpha}(\bm{x})$,
\begin{align*}
\inf_{\alpha\in[\alpha_0,1)}\left\{
\mathbb P\big(Y\in\tilde C_{1-\alpha}(\bm{x})\mid\bm X=\bm{x}\big)
-(1-\alpha)\right\}
&\geq
\inf_{\alpha\in [\alpha_0,1)}
\left\{
\mathbb P\big(Y\in\hat C_{1-\alpha}(\bm{x})\mid\bm X=\bm{x}\big)
-(1-\alpha)
\right\}\\
&\geq
-\sup_{\alpha\in [\alpha_0,1)}
\left|
\mathbb P\big(Y\in\hat C_{1-\alpha}(\bm{x})\mid\bm X=\bm{x}\big)
-(1-\alpha)
\right|.
\end{align*}
Taking the limit inferior on both sides and applying
Theorem~\ref{thm: asymptotic cov unif}(a) proves the claim.
\end{proof}

\subsection{Proof of Theorem \ref{thm: consistencycal}}
\label{app:calibration:consistency}

Define the oracle calibration curve
\[
\mathbb{H}_n^{\circ}(t\mid\bm{x};\mathcal{D}_{\mathrm{tr}})=\sum_{i\in\mathcal{D}_{\mathrm{cal}}}\hat w_{n,i}(\bm{x})\,\mathbf{1}\{u_i^{\circ}\leq t\},
\]
that is, the calibration curve with each $u_{n,i}$ replaced by its population counterpart $u_i^{\circ}=\Ftrue{R_i}{\bm{X}_i;\mathcal{D}_{\mathrm{tr}}}$.
We first establish the uniform consistency of the oracle calibration curve in Lemma~\ref{lem: oracle curve}, and then use it to prove Theorem~\ref{thm: consistencycal}.

\begin{lemma}[Uniform consistency of oracle calibration curve]
\label{lem: oracle curve}
Suppose that the forest construction satisfies Assumptions~\ref{forestass1}--\ref{forestass5}, and that $F_Y(\cdot\mid\bm{x}')$ is continuous for $P_{\bm{X}}$-almost every $\bm{x}'\in\mathcal{X}$.
Let
$
\hat B_n(\bm{x})=\sup_{t\in[0,1]}\big|\mathbb{H}_n^{\circ}(t\mid\bm{x};\mathcal{D}_{\mathrm{tr}})-t\big|.
$
Then, for every $\varepsilon>0$, as $n\to\infty$,
\begin{equation}
\Prob\big(\hat B_n(\bm{x})>\varepsilon\,\big|\,\bm{X}=\bm{x},\,D_{\mathrm{tr}}=\mathcal{D}_{\mathrm{tr}}\big)\to0.
\label{eqn: oracle uniform}
\end{equation}
\end{lemma}

\begin{proof}
By Lemma~\ref{lem:residual-quantile}(a) and the assumed continuity of $F_Y(\cdot\mid\bm{x}')$ for $P_{\bm{X}}$-almost every $\bm{x}'$, the CDF $\Ftrue{\cdot}{\bm{X}_i;\mathcal{D}_{\mathrm{tr}}}$ is almost surely continuous. 
Hence, by the probability integral transform,
\begin{equation}
u_i^{\circ}\mid \bm{X}_i,\,D_{\mathrm{tr}}=\mathcal{D}_{\mathrm{tr}}\sim\mathrm{Unif}[0,1],
\; \text{ for } i\in\mathcal{D}_{\mathrm{cal}},
\label{eqn: oracle PIT}
\end{equation}
and the same holds conditional on $\bm{X}=\bm{x}$, since the test point is independent of the training and calibration data.

\smallskip
\noindent\textbf{Step 1: Pointwise consistency of the oracle calibration curve.} \quad
Fix $t\in[0,1]$. For a tree $b$, let $\mathcal{I}_b$ denote its subsample, which is uniform over the subsets of $\mathcal{D}_{\mathrm{cal}}$ of size $s_n$.
Let $\hat{\mathcal{L}}_b(\bm{x})$ be the set of observations in the estimation half of $\mathcal{I}_b$ that fall in the leaf containing $\bm{x}$, which is nonempty by \ref{forestass4}, and let
\[
T_b^{\circ}(t,\bm{x})=\frac{1}{|\hat{\mathcal{L}}_b(\bm{x})|}\sum_{i\in\hat{\mathcal{L}}_b(\bm{x})}\mathbf{1}\{u_i^{\circ}\leq t\}.
\]

\smallskip
\noindent\emph{(i) Mean of a single tree.} \quad
We show that, for every fixed $\mathcal{I}\subset\mathcal{D}_{\mathrm{cal}}$ with $|\mathcal{I}|=s_n$,
\begin{equation}
\E\big[T_b^{\circ}(t,\bm{x})\,\big|\,\mathcal{I}_b=\mathcal{I},\,\bm{X}=\bm{x},\,D_{\mathrm{tr}}=\mathcal{D}_{\mathrm{tr}}\big]=t.
\label{eqn: tree mean}
\end{equation}
Let $\mathcal{G}_b$ denote the $\sigma$-algebra generated by $\mathcal{I}_b$ and its division into halves, the observations in the splitting half, the covariates of the estimation half, and the remaining tree randomization.
By honesty \ref{forestass1}, the residuals in the estimation half are not used to construct the tree. 
Therefore, $\hat{\mathcal{L}}_b(\bm{x})$ is fixed given $\mathcal{G}_b$, while each $u_i^{\circ}$, for each index $i$ that belongs to the estimation half of the subsample, is still $\mathrm{Unif}[0,1]$, by \eqref{eqn: oracle PIT} and the independence of the calibration observations.
Hence,
\[
\E\big[T_b^{\circ}(t,\bm{x})\,\big|\,\mathcal{G}_b,\,\bm{X}=\bm{x},\,D_{\mathrm{tr}}=\mathcal{D}_{\mathrm{tr}}\big]
=\frac{1}{|\hat{\mathcal{L}}_b(\bm{x})|}\sum_{i\in\hat{\mathcal{L}}_b(\bm{x})}
\Prob\big(u_i^{\circ}\leq t\,\big|\,\mathcal{G}_b,\,\bm{X}=\bm{x},\,D_{\mathrm{tr}}=\mathcal{D}_{\mathrm{tr}}\big)
=t,
\]
and \eqref{eqn: tree mean} follows by the tower property, since $\mathcal{I}_b$ is determined by $\mathcal{G}_b$.

\smallskip
\noindent\emph{(ii) Concentration of the forest average.} \quad
By the definition of the DRF weights, $\mathbb{H}_n^{\circ}(t\mid\bm{x};\mathcal{D}_{\mathrm{tr}})$ is the average of $T_b^{\circ}(t,\bm{x})$ over the trees, i.e.,
\[
\mathbb{H}_n^{\circ}(t\mid\bm{x};\mathcal{D}_{\mathrm{tr}})= \sum_{i\in\mathcal{D}_{\mathrm{cal}}}
\bigg(\frac{1}{n_{tree}}\sum_{b=1}^{n_{tree}}\frac{\mathbf{1}\{i\in\hat{\mathcal{L}}_b(\bm{x})\}}{|\hat{\mathcal{L}}_b(\bm{x})|}\bigg)\mathbf{1}\{u_i^{\circ}\leq t\}
=\frac{1}{n_{tree}}\sum_{b=1}^{n_{tree}}T_b^{\circ}(t,\bm{x}).
\]

Under the infinite-forest convention adopted throughout our analysis, and since $\mathcal{I}_b$ is sampled uniformly from all subsets of $\mathcal{D}_{\mathrm{cal}}$ of size $s_n$, we have
\begin{equation}
\mathbb{H}_n^{\circ}(t\mid\bm{x};\mathcal{D}_{\mathrm{tr}})
=\E\big[T_b^{\circ}(t,\bm{x})\,\big|\,\mathcal{D}_{\mathrm{cal}},\,\bm{X}=\bm{x},\,D_{\mathrm{tr}}=\mathcal{D}_{\mathrm{tr}}\big]
=\binom{n}{s_n}^{-1}\sum_{\substack{\mathcal{I}\subset\mathcal{D}_{\mathrm{cal}}\\ |\mathcal{I}|=s_n}}h_n((\bm{X}_i, R_i)_{i\in\mathcal{I}}),
\label{eqn: oracle ustat}
\end{equation}
where
\[
h_n((\bm{X}_i, R_i)_{i\in\mathcal{I}})
=\E\big[T_b^{\circ}(t,\bm{x})\,\big|\,\mathcal{I}_b=\mathcal{I},\,\mathcal{D}_{\mathrm{cal}},\,\bm{X}=\bm{x},\,D_{\mathrm{tr}}=\mathcal{D}_{\mathrm{tr}}\big]
\]
is the tree-level curve $T_b^{\circ}(t,\bm{x})$ for a tree grown on $\mathcal{I}$, averaged over the tree randomization only (the random division of $\mathcal{I}$ into halves and the random choice of splits).
Each $h_n((\bm{X}_i, R_i)_{i\in\mathcal{I}})$ takes values in $[0,1]$, depends only on the observations in $\mathcal{I}$, and is symmetric in them by \ref{forestass3}.
Hence $\mathbb{H}_n^{\circ}(t\mid\bm{x};\mathcal{D}_{\mathrm{tr}})$ is a U-statistic of order $s_n$ with kernel $h_n$; see \citet{mentch2016quantifying} for this view of subsampled forests. 

By the tower property and \eqref{eqn: tree mean}, the kernel has mean
\[
\E\big[h_n((\bm{X}_i, R_i)_{i\in\mathcal{I}})\,\big|\,\bm{X}=\bm{x},\,D_{\mathrm{tr}}=\mathcal{D}_{\mathrm{tr}}\big]
=\E\big[T_b^{\circ}(t,\bm{x})\,\big|\,\mathcal{I}_b=\mathcal{I},\,\bm{X}=\bm{x},\,D_{\mathrm{tr}}=\mathcal{D}_{\mathrm{tr}}\big]
=t.
\]

Hoeffding's inequality for U-statistics \citep{hoeffding1963probability} then gives, for every $\eta>0$,
\begin{equation}
\Prob\big(|\mathbb{H}_n^{\circ}(t\mid\bm{x};\mathcal{D}_{\mathrm{tr}})-t|>\eta\,\big|\,\bm{X}=\bm{x},\,D_{\mathrm{tr}}=\mathcal{D}_{\mathrm{tr}}\big)
\leq 2\exp\big(-2\floor*{n/s_n}\,\eta^2\big)\to0,
\label{eqn: oracle pointwise}
\end{equation}
since $s_n/n\to0$ by \ref{forestass5}.

\smallskip
\noindent\textbf{Step 2: Uniform consistency of the oracle calibration curve.} \quad
Since $\mathbb{H}_n^{\circ}$ is nondecreasing in $t$, for every integer $K\geq1$,
\[
\hat B_n(\bm{x})\leq\max_{0\leq j\leq K}\big|\mathbb{H}_n^{\circ}(j/K\mid\bm{x};\mathcal{D}_{\mathrm{tr}})-j/K\big|+\frac1K.
\]
Given $\varepsilon>0$, fix $K>2/\varepsilon$. The union bound over the $K+1$ grid points and \eqref{eqn: oracle pointwise} with $\eta=\varepsilon/2$ give
\begin{equation*}
\Prob\big(\hat B_n(\bm{x})>\varepsilon\,\big|\,\bm{X}=\bm{x},\,D_{\mathrm{tr}}=\mathcal{D}_{\mathrm{tr}}\big)\to0.
\end{equation*}
\end{proof}

We are now ready to provide a proof for Theorem~\ref{thm: consistencycal}.

\begin{proof}[Proof of Theorem~\ref{thm: consistencycal}]
Fix $\delta>0$. For every $i\in\mathcal{D}_{\mathrm{cal}}$ and $t\in[0,1]$,
\[
\mathbf{1}\{u_i^{\circ}\leq t-\delta\}-\mathbf{1}\{|u_{n,i}-u_i^{\circ}|>\delta\}
\leq\mathbf{1}\{u_{n,i}\leq t\}
\leq\mathbf{1}\{u_i^{\circ}\leq t+\delta\}+\mathbf{1}\{|u_{n,i}-u_i^{\circ}|>\delta\}.
\]
Multiply by $\hat w_{n,i}(\bm{x})\geq0$, sum over $i\in\mathcal{D}_{\mathrm{cal}}$, and use $\mathbf{1}\{|u_{n,i}-u_i^{\circ}|>\delta\}\leq|u_{n,i}-u_i^{\circ}|/\delta$ to obtain
\[
\mathbb{H}_n^{\circ}(t-\delta\mid\bm{x};\mathcal{D}_{\mathrm{tr}})-\frac{\hat A_n(\bm{x})}{\delta}
\leq\Hhat{t}{\bm{x};\mathcal{D}_{\mathrm{tr}}}
\leq\mathbb{H}_n^{\circ}(t+\delta\mid\bm{x};\mathcal{D}_{\mathrm{tr}})+\frac{\hat A_n(\bm{x})}{\delta},
\]
where $\mathbb{H}_n^{\circ}$ equals $0$ for $t<0$ and $1$ for $t>1$.

Therefore, for every $\delta>0$,
\[
\sup_{t\in[0,1]}\big|\Hhat{t}{\bm{x};\mathcal{D}_{\mathrm{tr}}}-t\big|
\leq\hat B_n(\bm{x})+\delta+\frac{\hat A_n(\bm{x})}{\delta}.
\]
Taking the infimum over $\delta>0$ gives
\begin{equation}
\sup_{t\in[0,1]}\big|\Hhat{t}{\bm{x};\mathcal{D}_{\mathrm{tr}}}-t\big|
\leq\hat B_n(\bm{x})+2\sqrt{\hat A_n(\bm{x})}.
\label{eqn: curve bound}
\end{equation}

Fix $\varepsilon>0$. 
If the left-hand side of \eqref{eqn: curve bound} exceeds $\varepsilon$, then at least one of the two terms on the right-hand side exceeds $\varepsilon/2$. 
Hence, by the union bound,
\begin{align*}
&\Prob\Big(\sup_{t\in[0,1]}\big|\Hhat{t}{\bm{x};\mathcal{D}_{\mathrm{tr}}}-t\big|>\varepsilon\,\Big|\,\bm{X}=\bm{x},\,D_{\mathrm{tr}}=\mathcal{D}_{\mathrm{tr}}\Big)\\
&\quad\leq\Prob\Big(\hat B_n(\bm{x})>\frac{\varepsilon}{2}\,\Big|\,\bm{X}=\bm{x},\,D_{\mathrm{tr}}=\mathcal{D}_{\mathrm{tr}}\Big)
+\Prob\Big(2\sqrt{\hat A_n(\bm{x})}>\frac{\varepsilon}{2}\,\Big|\,\bm{X}=\bm{x},\,D_{\mathrm{tr}}=\mathcal{D}_{\mathrm{tr}}\Big)\\
&\quad=\Prob\Big(\hat B_n(\bm{x})>\frac{\varepsilon}{2}\,\Big|\,\bm{X}=\bm{x},\,D_{\mathrm{tr}}=\mathcal{D}_{\mathrm{tr}}\Big)
+\Prob\Big(\hat A_n(\bm{x})>\frac{\varepsilon^2}{16}\,\Big|\,\bm{X}=\bm{x},\,D_{\mathrm{tr}}=\mathcal{D}_{\mathrm{tr}}\Big).
\end{align*}
The first term converges to zero by Lemma~\ref{lem: oracle curve}, and the second by Assumption~\ref{ass:weighted_oob_pit}, which proves our claim.
\end{proof}

\clearpage
\section{Estimating the distribution of the residuals vs.\ the distribution of $y$}
\label{app:y_vs_r}
\begin{figure}[H]
  \centering
  \includegraphics[width=\linewidth]{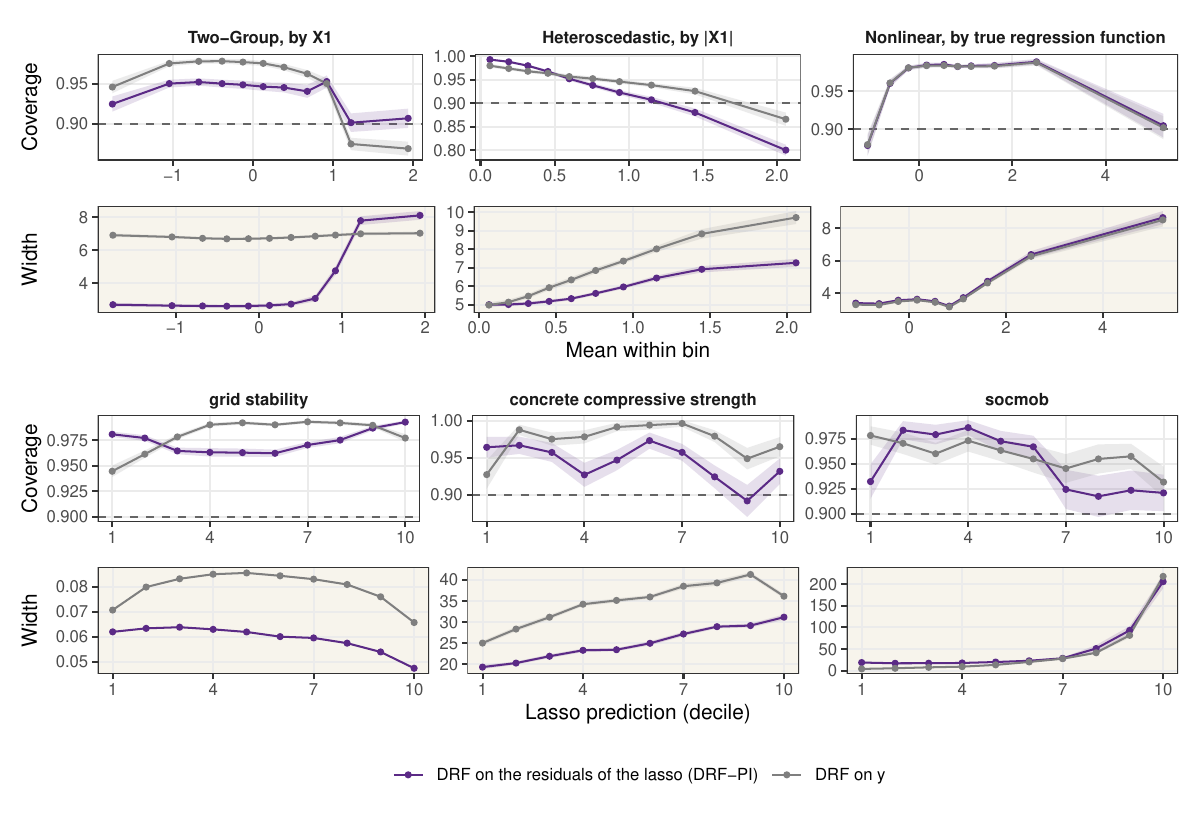}
  \caption{Coverage and width of DRF-PI fit to the residuals of a lasso base learner (purple) and to the response $y$ directly (grey), for the three simulation designs (top) and three OpenML datasets (bottom). 
  Simulation test points are binned as in Figure~\ref{fig:sim-binned}, and coverage is the exact conditional coverage; OpenML test points are binned by deciles of the lasso prediction, and coverage is the observed coverage. 
  Lines are means over 50 runs, with $\pm 1.96$ standard error bands. 
  }
  \label{fig:y_vs_r}
\end{figure}

We propose using DRF-PI to estimate the distribution of the residuals from the base learner $\hat f$. This enables the use of DRF-PI in general data analysis pipelines, where researchers often have a preference for the prediction model (preferring, for example, interpretable models to inform future scientific experiments). An alternative, however, is to use DRF-PI directly on the response $Y$. Through numerical experiments, we found that fitting DRF to the \textit{residuals} allows our method to leverage the variation already explained by the base model, which in some cases simplified the conditional distribution that the DRF must learn. Examples are in Figure~\ref{fig:y_vs_r}.

\section{The TCGA example: details and other experiments}
\label{app:tcga}

\subsection{TCGA lookup table}

\begin{table}[H]
  \centering
  \footnotesize
  
\begin{tabular}{llr}
\toprule
Code & Cancer type & Test tumors\\
\midrule
ACC & Adrenocortical cancer & 20\\
BLCA & Bladder urothelial carcinoma & 95\\
BRCA & Breast invasive carcinoma & 216\\
CESC & Cervical \& endocervical cancer & 64\\
CHOL & Cholangiocarcinoma & 11\\
\addlinespace
COAD & Colon adenocarcinoma & 94\\
DLBC & Diffuse large B-cell lymphoma & 7\\
ESCA & Esophageal carcinoma & 34\\
GBM & Glioblastoma multiforme & 28\\
HNSC & Head \& neck squamous cell carcinoma & 101\\
\addlinespace
KICH & Kidney chromophobe & 9\\
KIRC & Kidney clear cell carcinoma & 99\\
KIRP & Kidney papillary cell carcinoma & 45\\
LGG & Brain lower grade glioma & 104\\
LIHC & Liver hepatocellular carcinoma & 77\\
\addlinespace
LUAD & Lung adenocarcinoma & 89\\
LUSC & Lung squamous cell carcinoma & 99\\
MESO & Mesothelioma & 14\\
OV & Ovarian serous cystadenocarcinoma & 62\\
PAAD & Pancreatic adenocarcinoma & 29\\
\addlinespace
PCPG & Pheochromocytoma \& paraganglioma & 43\\
PRAD & Prostate adenocarcinoma & 106\\
READ & Rectum adenocarcinoma & 36\\
SARC & Sarcoma & 53\\
SKCM & Skin cutaneous melanoma & 27\\
\addlinespace
STAD & Stomach adenocarcinoma & 100\\
TGCT & Testicular germ cell tumor & 33\\
THCA & Thyroid carcinoma & 96\\
THYM & Thymoma & 21\\
UCEC & Uterine corpus endometrial carcinoma & 99\\
\addlinespace
UCS & Uterine carcinosarcoma & 14\\
UVM & Uveal melanoma & 16\\
\bottomrule
\end{tabular}

  \caption{TCGA study codes, the corresponding cancer types, and the number of test tumors of each type. Only types with at least 20 test tumors are shown in Figure~\ref{fig:mlh1}.}
  \label{tab:tcga_codes}
\end{table}

\subsection{XGBoost as the base learner}
Here, we rerun the study in Section~\ref{sec:tcga} using XGBoost as the base learner instead of the lasso. 
(All other details are unchanged.)
We fit XGBoost with a learning rate of $0.05$ and maximum tree depth of $4$, subsampling $80\%$ of the rows and $30\%$ of the genes for each tree.
The number of boosting rounds (at most $2{,}000$) was chosen by early stopping with patience $50$ on a validation set consisting of $20\%$ of the training data. 
XGBoost did not predict better than the lasso (test $R^2$ $0.75$ vs.\ the lasso's $0.85$).
The goal here, however, is not to compare base learners, rather, it is to assess the performance of prediction interval methods.

\begin{figure}[H]
  \centering
  \includegraphics[width=\textwidth]{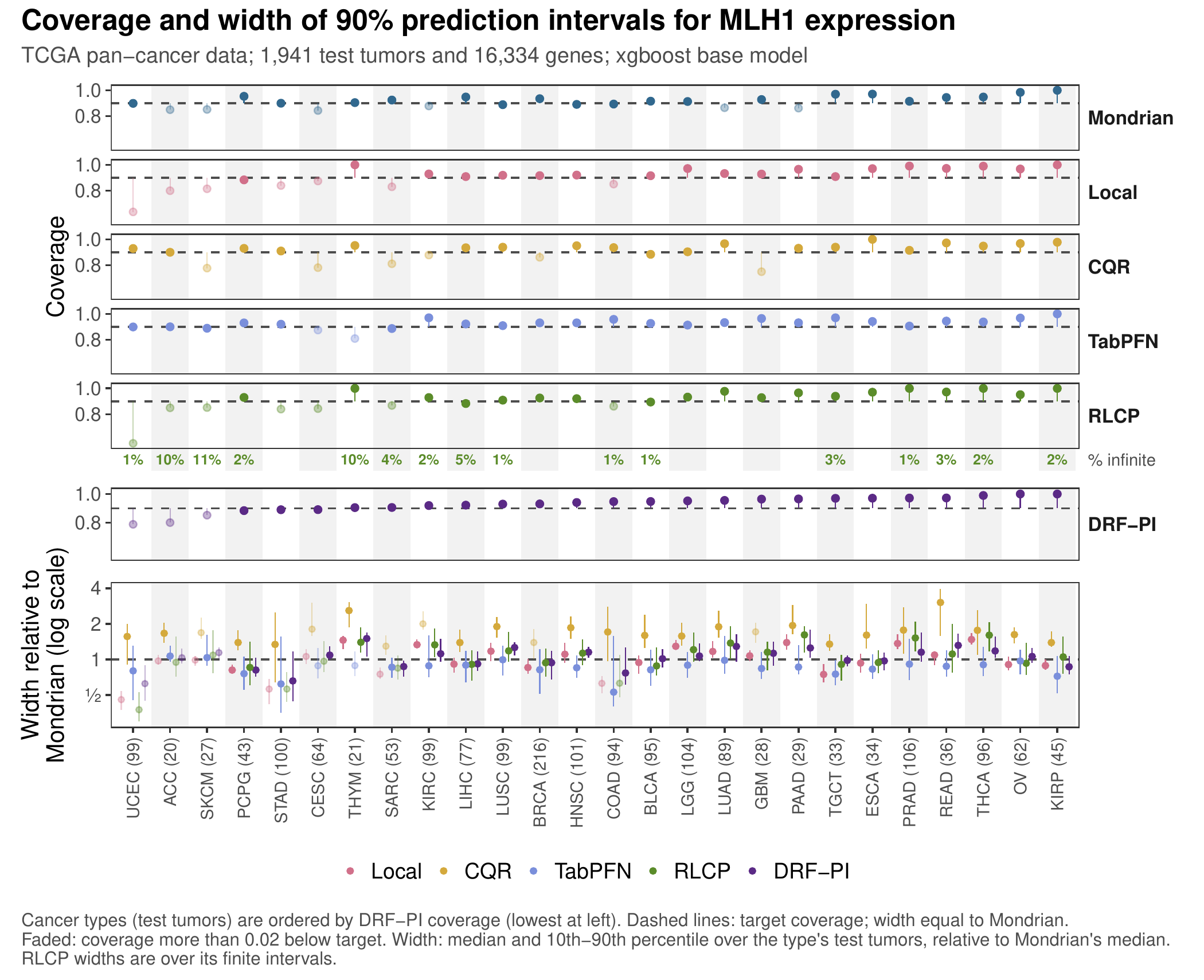}
    \caption{Figure~\ref{fig:mlh1} with XGBoost as the base model: coverage and width of $90\%$ prediction intervals for \textit{MLH1} expression within the 26 cancer types with at least 20 test tumors, on the same split.}
  \label{fig:mlh1_xgb}
\end{figure}

The results with XGBoost as the base model are similar to those with the lasso base model (Figure~\ref{fig:mlh1_xgb}).
DRF-PI undercovers in $3$ of the $26$ cancer types (UCEC $0.79$, ACC $0.80$, SKCM $0.85$), compared with $6$ for Mondrian and CQR and $7$ for Local.
TabPFN does better than it did with the lasso, undercovering in $2$ types.
CQR is again the widest method.
RLCP undercovers in 7 types, and about $10\%$ of its intervals are again infinite in 3 types (ACC, SKCM, THYM).

\section{Additional OpenML datasets}
\label{app:more_openml}

Here, we show performance of prediction interval methods for the remainder of the OpenML datasets, as described in Section~\ref{sec:openml}.
\begin{figure}[H]
  \centering
  \includegraphics[width=\linewidth,page=1]{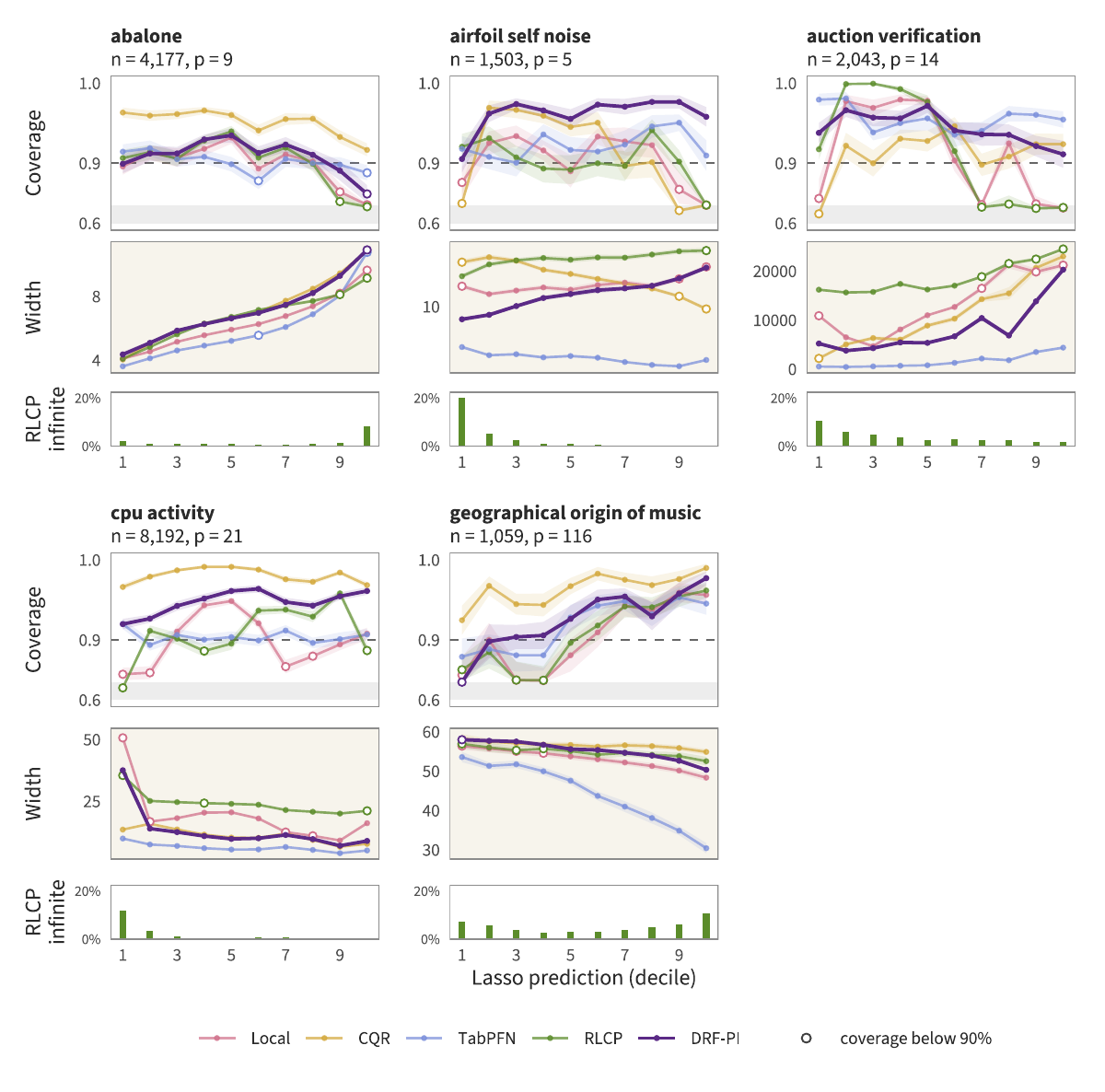}
  \caption{As Figure~\ref{fig:openml-main}, for further datasets (1 of 3).}
  \label{fig:openml-app1}
\end{figure}

\begin{figure}[H]
  \centering
  \includegraphics[width=\linewidth,page=2]{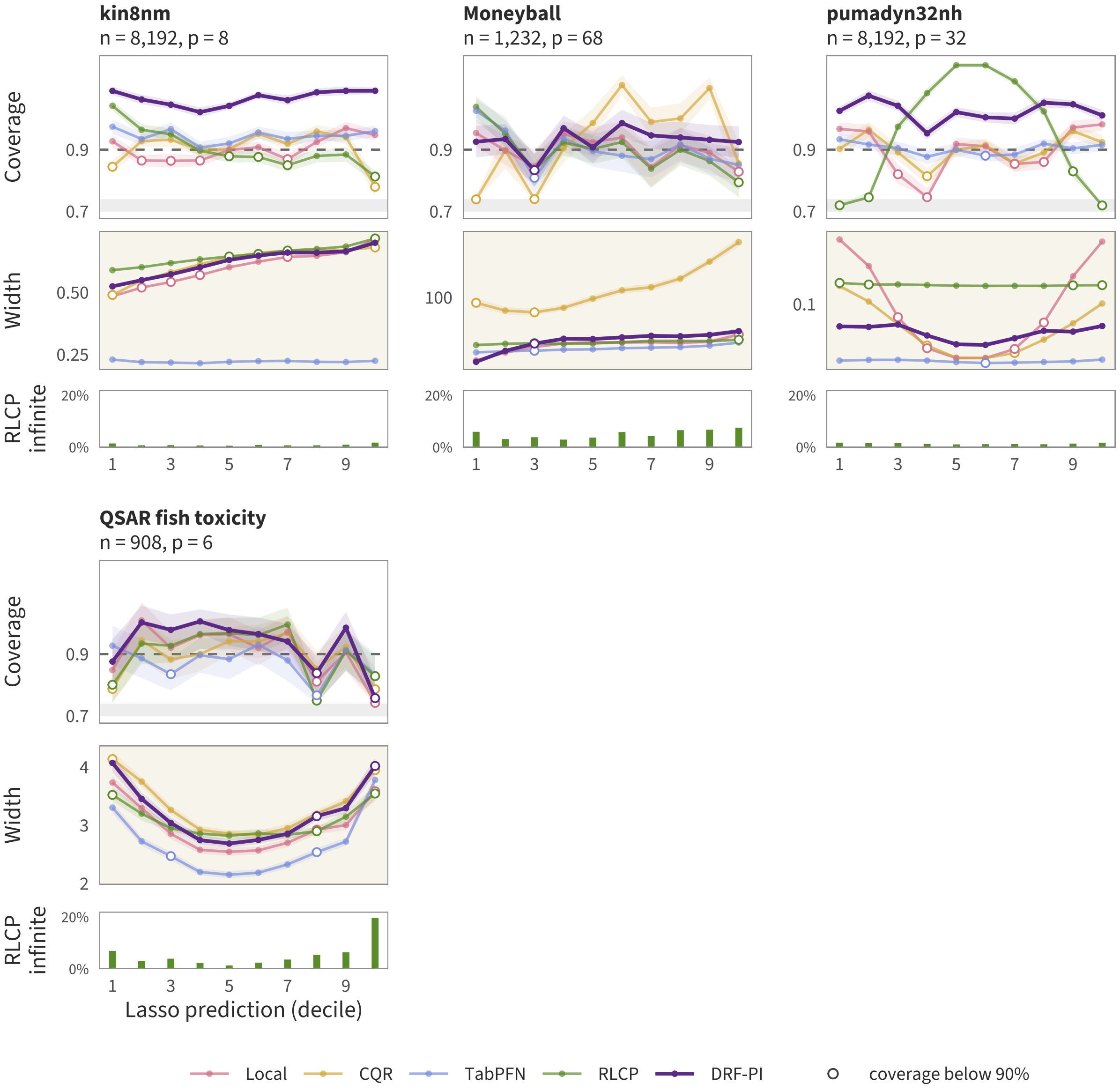}
  \caption{As Figure~\ref{fig:openml-main}, for further datasets (2 of 3).}
  \label{fig:openml-app2}
\end{figure}

\begin{figure}[H]
  \centering
  \includegraphics[width=\linewidth,page=3]{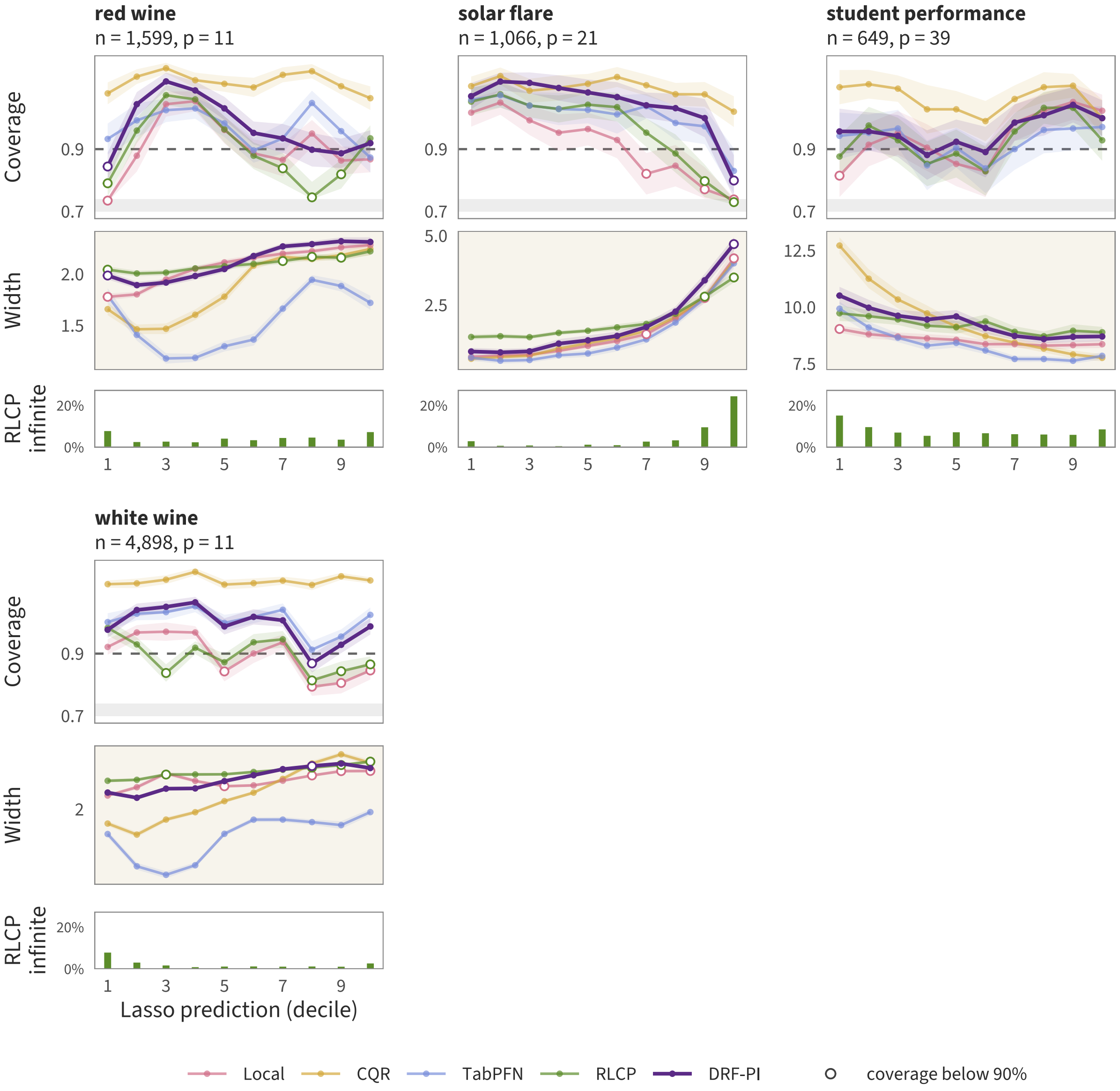}
  \caption{As Figure~\ref{fig:openml-main}, for further datasets (3 of 3).}
  \label{fig:openml-app3}
\end{figure}

\section{Why not conformalize on the probability scale?}
\label{app:dcp}

Section~\ref{sec:method:conformalize} shows that a CQR-style global correction of the initial interval can lower coverage where it is already too low.
Here we repeat the comparison with distributional conformal prediction \citep[DCP;][]{chernozhukov2021distributional}, which conformalizes on the probability scale instead of adding a common width to every interval.
DCP fits the DRF to the residuals on one half of the calibration set, scores each point of the other half by $|\hat{\mathbb{F}}_n(r_i \mid \bm{x}_i) - 1/2|$, and takes the conformal quantile $\hat q$ of these scores; the interval at $\bm{x}$ is $\hat f(\bm{x}) + [\hat{\mathbb{Q}}_n(1/2 - \hat q \mid \bm{x}), \hat{\mathbb{Q}}_n(1/2 + \hat q \mid \bm{x})]$.

\begin{figure}[H]
  \centering
  \includegraphics[width=\textwidth]{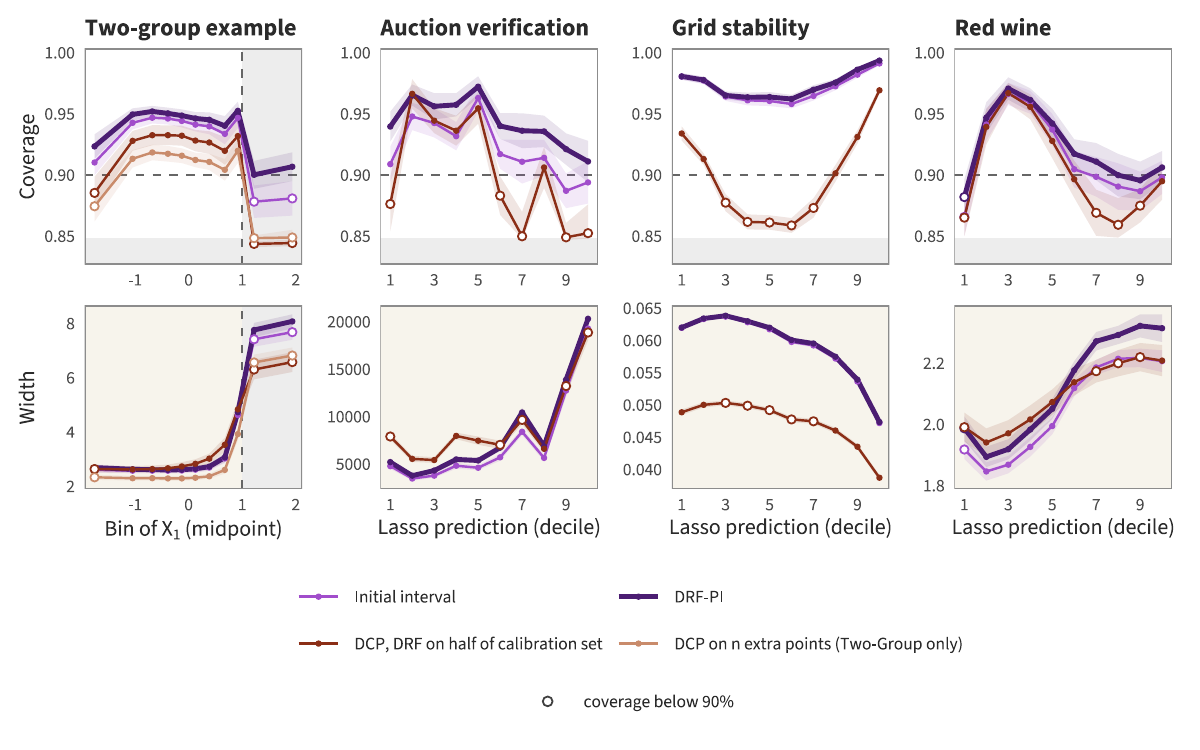}
  \caption{\textbf{Conformalizing on the probability scale (DCP) also lowers coverage in the worst-covered groups.}
  As Figure~\ref{fig:conformal_compare}, with DCP instead of the CQR-style correction: the DRF is fit on half of the calibration set and DCP is computed on the other half; in the two-group panel, also with the DRF fit on the full calibration set and DCP computed on $n$ extra points.
  Lasso base model; averages over 50 simulation runs or random splits, with bands of $\pm 1.96$ standard errors.
  Below $0.85$, the coverage axis is compressed (grey band).
  Open circles mark bins where coverage is below $90\%$ by more than $1.96$ standard errors.}
  \label{fig:conf_dcp}
\end{figure}

Figure~\ref{fig:conf_dcp} shows the results.
In the two-group example, DCP lowers minority coverage below that of the initial interval, even when given $n$ extra points for calibration.
Because DCP removes the same probability from every interval, the minority, whose initial interval already undercovers, loses as much coverage as the majority.
On the OpenML datasets, DCP attains nominal coverage overall but undercovers in some deciles of every dataset.

\end{document}